\documentclass[11pt]{article}
\usepackage{amsfonts,color}
\usepackage{amsmath,amsthm}
\usepackage{hyperref}
\hypersetup{colorlinks,urlcolor=blue}
\usepackage{slashed}
\usepackage[all]{xy}
\xyoption{rotate}
\usepackage{graphicx}
\usepackage{verbatim}

\usepackage{mathrsfs}
\usepackage{bbm}

\usepackage{amssymb}
\usepackage{latexsym}

\DeclareMathAlphabet{\mathpzc}{OT1}{pzc}{m}{it}
\DeclareMathAlphabet\EuFrak{U}{euf}{m}{n}	%  the Bold Euler Fraktur
\SetMathAlphabet\EuFrak{bold}{U}{euf}{b}{n}	%  gothic font

\newcommand{\ovl}{\overline}

\newcommand{\wa}{\widehat}

\newcommand{\Aut}{ {\bf aut} }

\newcommand{\bs}{\boldsymbol}

\newcommand{\bsx}{{\boldsymbol x}}

\newcommand{\bsp}{{\boldsymbol p}}
\newcommand{\bsu}{{\boldsymbol u}}

\newcommand{\btau}{{\boldsymbol \tau}}
\newcommand{\brho}{{\boldsymbol \rho}}

\newcommand{\bB} {{\mathbb B}}
\newcommand{\bC} {{\mathbb C}}
\newcommand{\bF} {{\mathbb F}}

\newcommand{\bR} {{\mathbb R}}

\newcommand{\bU} {{\mathbb U}}

\newcommand{\bSU} {{\mathbb{SU}}}
\newcommand{\bSO} {{\mathbb{SO}}}
\newcommand{\bSL} {{\mathbb{SL}}}

\newcommand{\bGL}{{\mathbb{GL}}}
\newcommand{\bZ} {{\mathbb Z}}

\newcommand{\eps}{\epsilon}
\newcommand{\vareps}{\varepsilon}

\newcommand{\mA}{\mathcal A}
\newcommand{\mB}{\mathcal B}

\newcommand{\mD}{\mathcal D}

\newcommand{\mF}{\mathcal F}

\newcommand{\mH}{\mathcal H}
\newcommand{\mI}{\mathcal I}

\newcommand{\mM}{\mathcal M}

\newcommand{\mP}{\mathcal P}

\newcommand{\mS}{\mathcal S}
\newcommand{\mT}{\mathcal T}
\newcommand{\mX}{\mathcal X}

\newcommand{\mU}{\mathcal U}

\newcommand{\mW}{\mathcal W}

\newcommand{\efg}{\EuFrak g}

\newcommand{\efu}{\EuFrak u}

\newcommand{\sH}{\mathscr{H}}

\newcommand{\sP}{\mathscr{P}}

\newcommand{\rC}{\mathrm{C}}
\newcommand{\Hol}{\mathrm{Hol}}

\newcommand{\cPo}{ \hat\sP^\uparrow_+ }

\newcommand{\lb}{{\left\langle \right.}}
\newcommand{\rb}{{\left. \right\rangle}}

\newcommand{\ad}{{\mathrm{ad}}}

\newcommand{\supp}{{\mathrm{supp}} \, }

\newtheorem{thm}{Theorem}[section]

\newtheorem{lem}[thm]{Lemma}
\newtheorem{prop}[thm]{Proposition}

\newtheorem{defn}[thm]{Definition}

\theoremstyle{definition}
\newtheorem{ex}{Example}[section]
\newtheorem{rem}[ex]{Remark}

\theoremstyle{remark}

\numberwithin{equation}{section}

\begin{document}
\author{\textsc{Fabio Ciolli${}^1$, Giuseppe Ruzzi${}^2$ and Ezio Vasselli${}^2$} \\ \\
\small{${}^1$Dipartimento di Matematica e Informatica, Universit\`a della Calabria,}\\
\small{Via Pietro Bucci, Cubo 30B, I-87036 Rende, Italy.}  \\
\small{${}^2$Dipartimento di Matematica, Universit\`a di Roma ``Tor Vergata'',}\\
\small{Via della Ricerca Scientifica, I-00133 Roma,  Italy.}  \\
\small{\texttt{fabio.ciolli@unical.it, ruzzi@mat.uniroma2.it, ezio.vasselli@gmail.com }}
\\ \\ 
\emph{Dedicated to the memory of Sergio Doplicher} 
}

\title{Superselection sectors and covariance in curved spacetimes}  
\bigskip

\maketitle

\begin{abstract}
We study covariant superselection sectors of algebraic quantum field theories on 4-dimensional curved spacetimes with arbitrary topology. Extending our previous work, we introduce a notion of continuity for covariant cocycles over posets and establish their equivalence with covariant localized representations, thereby obtaining strongly continuous unitary representations of spacetime symmetries on superselection sectors. Furthermore, we associate with each covariant cocycle a unitary representation of the kernel of the covering morphism of the spacetime symmetry group, which provides a general notion extending the alternative between 
integer and half-integer spin in Minkowski spacetime. 
Finally, we construct models describing the interaction of leptonic fields with external flat non-abelian gauge potentials. These models reveal a non-trivial interplay between spacetime topology, gauge holonomy and observable quantities, and show how the holonomy representation of the external potential can be reconstructed from the observable charge component of the associated covariant cocycle and the corresponding Wilson loops.
\end{abstract}

%\tableofcontents

\section{Introduction}

The topic of this article concerns superselection sectors, a field in which 
Sergio Doplicher achieved some of his most important results together with 
Rudolf Haag and John Roberts.
The authors were introduced to algebraic quantum field theory and 
operator algebras through Sergio's lectures in his quantum mechanics course, 
known among the students at the Mathematics Institute of La Sapienza University
for the depth and variety of the mathematical topics covered.
%
%The proofs of some of the results proved here are inspired by the
%handwritten notes,
%kept by one of us, of those lectures.
%
It is therefore with deep gratitude that we dedicate this work to the memory of Sergio Doplicher. 

\medskip  

In recent years, axiomatic approaches to superselection sectors based on general posets have attracted renewed interest. In particular, a purely local construction of unitary braided tensor categories from a net of von Neumann algebras over posets which also applies to two-dimensional topological spin systems, has been developed in \cite{BBC25}. Related categorical approaches based on prefactorization algebras have also been investigated in \cite{BCNS25,BCS26}, providing a framework for the description of superselection sectors and their equivariant extensions over directed posets of spacetime regions.

\medskip 

Our focus here is on four-dimensional curved spacetimes $\mM$ with possibly non-trivial topology, where the interplay between spacetime symmetries, covariant net cohomology and topological gauge holonomies plays a central role. More precisely, we extend our previous work \cite{CRV24} in two directions. First, we remove the assumption of trivial fundamental group, thereby bringing Aharonov--Bohm-type effects into the picture, and investigate their interplay with spacetime symmetries for gauge groups that are not necessarily abelian. Second, we introduce a notion of continuity for spacetime symmetries acting on posets, which provides the appropriate framework for establishing strongly continuous unitary representations of the spacetime symmetry group on the associated superselection sectors.

\medskip 
The language that we adopt is again that of covariant cohomology of the 
observable net, that we now enrich with a continuity property. 
We show, Section \ref{A}, that continuous covariant cocycles of 
the observable net correspond with its covariant localized representations 
(technically: they are equivalent C*-categories).

\medskip 

In this setting, we are able to give a general notion of spin, 
whose type is encoded by the kernel of the covering morphism of the
spacetime symmetry group.
We assign to a covariant cocycle, and hence to the corresponding 
representation, a unitary representation of the above kernel, 
generalizing the notion of (half) integer spin in 
Minkowski space. 
This poses the question of whether a general form of the spin-statistics
theorem holds in our setting.
Actually, our examples (leptonic field in spaces with non-trivial topology)
exhibit both the encouraging situation in which the statistical phase equals
the type of the "spin" (Dirac string), and the case where the notion of spin
trivializes in contrast to a well-defined fermionic statistical phase
(double Dirac string). 

\medskip 

In Section \ref{B} we exhibit a class of models, based on interactions 
between the leptonic field and external flat 
$(\bSU(2) \times \bU(1))$-potentials. 
In analogy with the Dirac field \cite{DRV20}, the potentials define 
covariant cocycles carrying a non-trivial holonomy which, however, 
in general are not observable and live in the net of field operators
invariant under the centre of $\bSU(2) \times \bU(1)$ (hypercharge). 
This is not surprising in view of the fact that potentials based on 
non-abelian groups are not gauge invariant.
One may ask whether there is a way to keep track of the presence 
of an external potential by using only observable quantities. 
This is possible starting from the observation that any covariant cocycle
has an associated topologically trivial cocycle (charge component), 
that is observable; 
the map $\pi_1(\mM) \to \bC$ obtained by applying the left inverse 
to holonomies of the initial cocycle is gauge invariant, 
and fulfills the Mandelstam constraints characterizing Wilson loops \cite{Gil81}. Thus we are able to reconstruct 
the holonomy representation, and hence the potential itself, 
using the charge component and the Wilson loop. 

\medskip

In the final Section \ref{C}, we discuss our results and comment
on future developments.

\section{Covariant cohomology and representations of the observable net} 
\label{A}

In the present section, we analyze the relation between algebraic cocycles and representations of the observable net. Our main goal is to study this algebraic structure in a general setting, allowing for posets with nontrivial topology.

We proceed in two main steps. First, we develop an abstract framework of equivariant cocycles on covariant posets, with values in a topological group and without imposing localization properties. We then specialize this framework to the observable net equipped with a reference (vacuum) representation, defining covariant cocycles with values in the unitary group of the reference Hilbert space and subject to suitable localization and continuity conditions. Our main result establishes a one-to-one correspondence, up to equivalence, between these covariant cocycles and localized representations of the observable net.

To simplify the description of cohomology, we adopt the poset viewpoint, which is equivalent to the standard formulation in terms of simplicial sets (see, for instance, \cite{Rob90}).

\subsection{Equivariant cohomology}
\label{Aa}

We establish a decomposition of equivariant cocycles into Roberts cocycles and twisted group cocycles, extending earlier results \cite{CRV24}.

\paragraph{Covariant posets.} We consider partially ordered sets (\emph{posets}) modeled on families of regions of four-dimensional spacetime, encoding their topological, symmetry, and causal properties. In this section, however, we are concerned only with the first two aspects. Causal properties will be introduced later, in the context of covariant cohomology.\smallskip

Let $K$ be a nonempty poset. We require that $K$ satisfies 
the following properties  
\begin{enumerate}
\item for any $o\in K$ exists $a,e\in K$ s.t. $e<o<a$;
\item if $o<a$ exists $\hat o$ s.t. $o<\hat o<a$;
\end{enumerate}
We denote by $(a,o)$ a generic inclusion, meaning that either
$a\leq o$ or $o\leq a$. Such an inclusion is regarded as an elementary path
from $o$ to $a$. Its \textbf{opposite} is defined by
$\overline{(a,o)} \doteq (o,a)$. A \textbf{path} is a finite sequence of generic inclusions, written by juxtaposition,
such that the endpoint of each inclusion coincides with the starting point of the next one 
\begin{equation}
\label{eq.path}
p \doteq (o_n,o_{n-1})*(o_{n-1},o_{n-2})*\cdots*(o_3,o_2)*(o_2,o_1) \, .  
\end{equation}
The elements  $o_1$ and $o_n$ are called \textbf{starting point and endpoint of $p$}, respectively, and we write $p:o_1\to o_n$. Moreover if there is $a\in K$ s.t. $o_i\leq a$ for any $i=1,\ldots, n$, 
then $p$ is said to be \textbf{supported within $a$} and we write  $p\leq a$. The \textbf{opposite path} $\overline p$ is obtained by reversing the order of the inclusions and replacing each inclusion with its opposite:
\[
\overline p \doteq
\overline{(o_2,o_1)}*
\overline{(o_3,o_2)}*
\cdots*
\overline{(o_n,o_{n-1})}
: o_n \to o_1 .
\]
In the sequel, we shall often find it convenient to denote a path starting at $x$ and ending at $o$ by $p_{ox}$, and its opposite path by $p_{xo}$, thereby reversing the indices:
$p_{ox} \doteq \overline{p_{xo}}$.

A \textbf{loop at} $o$ is a path $p:o\to o$. If the endpoint of path $q:e\to o$ equals the starting point  of a path $p: o\to a$,  their
\textbf{composition} is defined by concatenation  $p*q : e\to a$.  
\begin{enumerate}
\setcounter{enumi}{2} 
\item The poset $K$ is \emph{pathwise connected}: for any $o,a\in K$ 
there is a path $p:o\to a$. 
\end{enumerate}
The set of paths is endowed with  a \textbf{homotopy equivalence relation}
$\simeq$. In the appendix, we recall the properties needed in this paper and refer the reader to \cite{Ruz05,BR09} for further details.\smallskip 

We finally assume that a topological group $\Lambda$ acts on the poset $K$, that is, there is a map $\Lambda\times K \ni (\lambda,o)\mapsto \lambda o\in K$
preserving inclusions:
\begin{enumerate}
\setcounter{enumi}{3}
\item if $o<a$, then $\lambda o<\lambda a$ for any $\lambda\in\Lambda$.
\end{enumerate}
We further require the action of $\Lambda$ to be \textbf{continuous}, in the following sense:
\begin{enumerate}
\setcounter{enumi}{4}
\item for any inclusion $o<a$, there exists a neighborhood $\mU$ of the identity $\iota$ in $\Lambda$ such that $\lambda o<a$ for any $\lambda\in\mU$.
\end{enumerate}
Continuity of the action of $\Lambda$ is a new input with respect to \cite{CRV24}. This requirement is needed for the existence of a continuous unitary representation of the symmetry group associated with covariant cocycles and for the analysis of their spectral properties. \smallskip

We refer to a pair $(K,\Lambda)$ satisfying the above properties as a \textbf{covariant poset}.

\paragraph{Equivariant cocycles and their decomposition.} Let $(K,\Lambda)$
be a covariant poset and $G$ be a topological group. 

\begin{defn}
\label{Aa:1}
An \textbf{equivariant cocycle} of $K$  with values in $G$, is a field $\mX:(o\leq a)\times \lambda\mapsto \mX_{ao}( \lambda)\in G$, together with a group morphism $U:\Lambda \to G$ satisfying the \textbf{cocycle equation} 
\begin{equation}
\label{Aa:2}
\alpha^{-1}_{\lambda}\Big(\mX_{\lambda a\,\lambda o}(\sigma)\Big)\, \mX_{oe}(\lambda)= 
 \mX_{ae}(\sigma\lambda) \, , \qquad e\leq o\leq a \, , \ \lambda,\sigma\in\Lambda \, , 
\end{equation}
where $\alpha_{\lambda}\doteq\mathrm{ad}_{U(\lambda)}$.
\end{defn}
Equation \eqref{Aa:2} implies that an equivariant cocycle $\mathcal{X}$ determines a Roberts cocycle $\zeta$ and a twisted group cocycle $\upsilon$, given by
\begin{itemize}
\item $\zeta_{ao} \doteq \mX_{ao}(\iota)$, for $o\leq a$, which satisfies
\begin{equation}
\label{Aa:5}
\zeta_{ao}\,\zeta_{oe}=\zeta_{ae} \, ,
\qquad e\leq o\leq a \ .
\end{equation}
\item $\upsilon_o(\lambda) \doteq \mX_{oo}(\lambda)$, for $o\in K$ and $\lambda\in\Lambda$, which satisfies
\begin{equation}
\label{Aa:6}
\alpha^{-1}_{\lambda}\big(\upsilon_{\lambda o}(\sigma)\big)\,
\upsilon_o(\lambda)
=
\upsilon_o(\sigma\lambda) \, ,
\qquad o\in K,\ \lambda,\sigma\in\Lambda \ . 
\end{equation}
\end{itemize}
Moreover, \eqref{Aa:2} yields the following \textbf{coupling relation} between the two cocycles
\begin{equation}
\label{Aa:7}
\upsilon_a(\lambda)\,\zeta_{ao}
=
\alpha^{-1}_{\lambda}\big(\zeta_{\lambda(ao)}\big)\,
\upsilon_o(\lambda) \, ,
\qquad o\leq a \, ,\ \lambda\in\Lambda \ .
\end{equation}

Roberts cocycles extend to opposite inclusions by setting $\zeta_{oa}\doteq\zeta^{-1}_{ao}$ for any 
$o\leq a$ and to paths $p= (a_n,a_{n-1})*(a_{n-1},a_{n-2})*\cdots*(a_2,a_1)$ as
\[
\zeta_p\doteq\zeta_{(a_n,a_{n-1})} \zeta_{(a_{n-1},a_{n-2})}\cdots \zeta_{(a_2,a_1)} \ .
\]
In particular $\zeta_{\overline{p}}=\zeta^{-1}_{p}$. Finally the cocycle equation implies \emph{homotopy invariance}: for every pair of homotopy equivalent path, $p\simeq q$, there holds $\zeta_p=\zeta_q$, see for instance \cite{Rob90,Rob04,Ruz05}. \smallskip

One can easily show that an equivariant cocycle can be equivalently described as a unitary representation of the groupoid obtained as the semidirect product of $\Lambda$ with the fundamental groupoid of $K$. However, we prefer to make explicit its underlying geometrical structure, as illustrated by the following result.
\begin{prop}
\label{Aa:8}
There is a one-to-one correspondence between equivariant cocycles $\mX$ with values in $G$ and pairs \
$(\zeta,\upsilon)$ of Roberts and twisted group cocycles 
with values in $G$ satisfying the coupling equation, given by
\begin{equation}
\label{Aa:9}
\mX_{ao}(\lambda)= \upsilon_a(\lambda)\,\zeta_{ao}
\end{equation}
\end{prop}
\begin{proof}
%First we prove that given $\zeta$ and $\upsilon$ as in the statement, the relation \eqref{}
%define an equivariant cocycle. 
Given $e\leq o\leq a$ and  $\lambda,\sigma\in\Lambda$ we have 
\begin{align*}
\alpha^{-1}_{\lambda}\Big({\mX}_{\lambda(ao)}(\sigma)\Big) {\mX}_{oe}(\lambda) &=
U^{-1}(\lambda)  \upsilon_{\lambda a}( \sigma)  \zeta_{\lambda(ao)}U(\lambda)
 \upsilon_o(\lambda)  \zeta_{oe}\\ 
& = 
U^{-1}(\lambda)  \upsilon_{\lambda a}( \sigma)U(\lambda) \alpha^{-1}_{\lambda}\Big( \zeta_{\lambda(ao)}\Big)  \upsilon_o( \lambda) \zeta_{oe}\\ 
& \stackrel{\eqref{Aa:7}}= 
\alpha^{-1}_\lambda\big(\upsilon_{\lambda a}(\sigma)\big) \,\upsilon_a(\lambda) 
 \,\zeta_{ao}\,  \zeta_{oe}\stackrel{\eqref{Aa:5},\eqref{Aa:6}}{=}   \upsilon_a(\sigma\lambda)\,  \zeta_{ae}
 = {\mX}_{ae}(\sigma\lambda) \, , 
\end{align*}
and this proves that $\mX$ is an equivariant cocycle. Assume that there are 
a Roberts and a twisted group cocycle  
$\tilde{\zeta}$ and $\tilde{\upsilon}$ satisfying the coupling equation and such that   
\[
\mX_{ao}(\lambda)= \tilde{\upsilon}_a(\lambda) \tilde{\zeta}_{ao}
\]
Then $\upsilon_a(\lambda)= \mX_{aa}(\lambda)= \tilde{\upsilon}_a(\lambda) \tilde{\zeta}_{aa}=  
\tilde{\upsilon}_a(\lambda)$,     
because $\tilde{\zeta}_{aa}=1$: any Roberts cocycle is equal to the identity when evaluated on a trivial inclusion. Furthermore
$\zeta_{ao}= \mX_{ao}(\iota)= \tilde{\upsilon}_a(\iota) \tilde{\zeta}_{ao} = \tilde{\zeta}_{ao}$, 
because the group cocycle equation implies that 
$\tilde{\upsilon}_o(\iota)= \alpha^{-1}_{\iota}\big(\tilde{\upsilon}_{o}( \iota)\big)\, \tilde{\upsilon}_o(\iota) = \tilde{\upsilon}_o(\iota) \tilde{\upsilon}_o(\iota)$ i.e. \,$\tilde{\upsilon}_o(\iota)=1$, 
and this completes the proof of uniqueness.  
\end{proof} 
%
%In view of this equivalence, we also use the term \textbf{equivariant cocycle} to refer to any pair $(\zeta$, $\upsilon)$ consisting of a Roberts cocycle and a twisted group cocycle satisfying the coupling relation \eqref{Aa:7}. 

We conclude this paragraph by introducing a notion that will be used later 
to prove the existence of unitary representations
in the sections regarding QFT.
\begin{defn}
\label{Aa:10}
Let $\mX$ be an  equivariant cocycle. We say that $\mX$ is \textbf{continuous in $\Lambda$ for any inclusion $o<a$} if 
the group morphism $U$ is continuous and if for any neighbourhood $\mI$ in $G$ of $\mX_{ao}(\iota)$ 
exists a neighborhood $\mU$ of the identity $\iota$ of $\Lambda$ such  that 
$\lambda o<a$ for any $\lambda\in \mU$ and  
\[
\mX_{\lambda^{-1} a\, o}(\lambda)\in \mI \, .
\]
\end{defn}
Observe that, as 
\[
\mX_{\lambda^{-1}a\,o}(\lambda)=U^{-1}(\lambda)\, \mX_{\lambda\lambda^{-1}a\, \lambda o}(\iota)\, U(\lambda) \, \mX_{oo}(\lambda)= 
U^{-1}(\lambda)\,\zeta_{a\, \lambda o }\,U(\lambda)\,\upsilon_{o}(\lambda),   
\]
and since $U$ is continuous, continuity of $\mX$ for any inclusion $o<a$
amounts to 
\begin{equation}
\label{Aa:11}
\zeta_{a\, \lambda o }\,U(\lambda)\,\upsilon_{o}(\lambda) \stackrel{\lambda\to\iota}{\longrightarrow} \zeta_{ao} \ .
\end{equation}
\subsection{The observable net and its representations}
\label{Ab}

We now move toward the applications to quantum field theory. We introduce 
the net of local observables, the observable net, and its representations.

\paragraph{Causal and covariant posets.} We consider a poset acted upon by a symmetry group and equipped with a causality relation. As already mentioned, the poset is regarded as an abstract counterpart of a family of regions of a four-dimensional spacetime, naturally partially ordered by inclusion and carrying the topological, causal, and symmetry information of the underlying spacetime. We do not, in general, assume the poset to be upward directed. Indeed, an upward-directed poset has trivial fundamental group, whereas the fundamental group of the poset is required to be isomorphic to that of the spacetime, which may be nontrivial. 
Furthermore, since the symmetry group  of spacetimes are, in general, not simply connected, we write the action in terms of its universal covering.

\smallskip

Let $(K,\Lambda)$ be a covariant poset satisfying the properties 1--5
introduced in Section \ref{Aa}. From now on, however,   $\Lambda$ is the universal covering 
of the symmetry group $\Lambda_0$. 
This amounts to saying that  the \textbf{kernel $\Pi$ of the covering morphism},  which is contained  in the center of $\Lambda$ and is isomorphic 
to the fundamental group of $\Lambda_0$,  acts trivially on  $K$: 
\begin{equation}
\label{Ab:1}
\lambda o=o \, , \qquad \lambda\in\Pi, \ o\in K. 
\end{equation}
The poset is endowed with a \textbf{causal disjoint relation $\perp$} a symmetric binary relation compatible with the symmetry group  
\begin{enumerate}
\setcounter{enumi}{5}
\item  if $o\perp a \  \Rightarrow  \ \lambda o\perp \lambda a$ for any  
$\lambda\in\Lambda$,   
\end{enumerate}
and it is compatible with the order relation 
\begin{enumerate}
\setcounter{enumi}{6}
\item if $a\perp o$ and $\tilde a\leq a$ then $\tilde a\perp o$; 
\item if $o<a$ exists $ \tilde o\in K$ s.t. $\tilde o< a$ and $\tilde o\perp o$;
\item if $o\perp \tilde o$ exists $a\in K$ s.t. $\tilde o<a$ and $a\perp o$.
\end{enumerate}
Notice that by 9.--7. if $o\perp \tilde o$ then exists $\hat o$ s.t. 
$\hat o \perp o,\, \tilde o$.  We finally assume that 
\begin{enumerate}
\setcounter{enumi}{9} 
\item given $a,o\perp e$ and a path $p:a\to o$, exists a path $q:a\to o$ s.t. $q\simeq p$ 
and  $q\perp e$,    
\end{enumerate} 
where $q\perp e$ means that all the elements of $p$ are causally disjoint from $e$.
This property has been proved for the diamonds of an arbitrary 4-d globally hyperbolic spacetime \cite{BR09}. It also holds trivially for other important examples in simply connected spacetimes, such as double cones and spacelike cones in Minkowski spacetime, and hypercones in the future lightcone, since in all these cases the causal complement of every element of the poset is pathwise connected.

\paragraph{The observable net.} 
We now introduce the net of local observables, the observable net, over a causal and covariant poset $(K,\perp,\Lambda)$. The physical properties characterizing local observables in Minkowski space, such as isotony, causality, and covariance, must be reformulated to account for the fact that the underlying poset is not required to be upward directed. \smallskip 

We call \textbf{observable net} a causal and covariant net of $\rC^*$-algebras i.e. 
a triple $(\mA_K,\jmath,\eta)$  where  $\mA_K$ is a correspondence associating to any element $o$ of the poset a unital $\mathrm{C}^*$-algebra $\mA_o$
and $\jmath$ associates to any inclusion $o\leq a$ 
a unital injective $*-$morphim $\jmath_{ao}:\mA_o\to\mA_a$ satisfying 
\emph{isotony},  $\jmath_{ao}\circ \jmath_{oe}=\jmath_{ae}$ for any inclusion $e\leq o\leq a$, and 
\emph{causality}, $[\jmath_{ao_1}(\mA_{o_1}), \jmath_{ao_2}(\mA_{o_2})]=0$  for any    
$(o_1\perp o_2)\leq a$.
$\eta$ associates to any pair $o,\lambda$ an isomorphism 
$\eta_{o,\lambda}:\mA_{o}\to\mA_{\lambda o}$ satisfying 
\begin{itemize}
\item $\eta_{a,\lambda}\circ \jmath_{ao}= \jmath_{\lambda a\, \lambda o}\circ \eta_{o,\lambda}$ for any inclusion $o\leq a$ \hfill (covariance) 
\item $\eta_{\sigma o,\lambda}\circ \eta_{o,\sigma} = \eta_{o,\lambda\sigma}$ for any $o$ and $\lambda,\sigma\in\Lambda$ 
\hfill (group cocycle) 
\end{itemize}

\paragraph{Representations.} Representations of nets of 
$\rC^*$-algebras defined over arbitrary posets, called net-representations, were introduced in \cite{RV11}. Here we further develop this notion by discussing covariance and continuity with respect to the symmetry group, as well as causality. For brevity, we omit the prefix "net-" from "representation"
\smallskip

Given the observable $(\mA_K,\jmath,\eta)$, a \textbf{representation} is a pair $(\pi,J)$ where 
$\pi$ associates to any $o$ 
a representation $\pi_o$ of $\mA_o$ on the  Hilbert space $\mH_\pi$,
$J$ associates 
to any inclusion $o\leq a$ a unitary operator $J_{ao}$ on the Hilbert space $\mH_\pi$
such that 
\begin{itemize}
\item $J_{ao}\cdot J_{oe}=J_{ae}$ for any   $e\leq o\leq a$;
\item $\mathrm{ad}_{J_{ao}}\circ \pi_o=\pi_a\circ \jmath_{ao}$ for any $o\leq a$. 
\end{itemize}
Causality for representations of nets defined over arbitrary posets has to be treated differently from that usually considered in quantum field theory on Minkowski spacetime. Following \cite{Vas15}, a representation $(\pi,J)$ is said to be \textbf{causal} whenever 
\begin{itemize}
\item $[(\mathrm{ad}_{J_p}\circ\pi_o)(\mA_o),\pi_a(\mA_a)]=0$ for any $o\perp a$ and any path
$p:o\to a$.
\end{itemize}
The last property is symmetric, since it is equivalent to $[\pi_o(\mA_o),(\mathrm{ad}_{J_{\overline{p}}}\circ\pi_a)(\mA_a)]=0$, and extends the causality relation naturally induced on representations by the causality of the net. Indeed, whenever 
$e> a\perp o $, for any  $A\in\mA_a$ and $B\in\mA_o$,  the latter gives  
\begin{align*}
(\mathrm{ad}_{J_{(a,e)*(e,o)}}\circ\pi_o)(B)\, \pi_a(A) & = 
J_{(a,e)}\, \pi_e(\jmath_{eo}(B))\,\pi_e(\jmath_{ea}(A)) J_{(e,a)}\\
& =J_{(a,e)}\, \pi_e\big(\jmath_{eo}(B)\, \jmath_{ea}(A)\big) \, J_{(e,a)}= 
J_{(a,e)}\,  \pi_e\big(\jmath_{ea}(A)\,\jmath_{eo}(B)\big)\, J_{(e,a)}\\
& = \pi_a(A)\, J_{(a,e)} J_{(e,o)}\pi_o(B) J_{(o,e)}J_{(e,a)} \\
& =
\pi_a(A)\, (\mathrm{ad}_{J_{(a,e)*(e,o)}}\circ\pi_o)(B) 
\end{align*} 
The representation $(\pi,J)$  is said to be \textbf{covariant} 
if there is a field $V:(o,\lambda)\mapsto V_o(\lambda)$ of unitary operators on $\mH_\pi$ such that 
\begin{itemize}
\item $\mathrm{ad}_{V_o(\lambda)}\circ\pi_o = \pi_{\lambda o }\circ {\eta_{o,\lambda}}$ for any $o\in K$ and $\lambda\in\Lambda$; 
\item $V_{\lambda o}(\sigma )\, V_o(\lambda) = V_o(\sigma\lambda)$ for any $o\in K$ and any $\lambda,\sigma\in\Lambda$; 
\item  $V_a(\lambda )\, J_{ao} = J_{\lambda a\,\lambda o}\, V_{o}(\lambda)$ for any inclusion $o\leq a$ and any  $\lambda\in\Lambda$. 
\end{itemize}

It is worth observing that, by the properties listed above, the pair 
\emph{$(J,V)$ is nothing but an equivariant cocycle taking values in the group $\mU(\mH_\pi)$ of unitaries of $\mH_\pi$}, where in this case the morphism from $\Lambda$ to $\mU(\mH_\pi)$
is trivial i.e. $U(\lambda)= 1_{\mH_\pi}$ for any $\lambda\in\Lambda$. On this ground, we equip $\mU(\mH_\pi)$ with the weak topology and 
say that $(\pi,J,V)$ is \textbf{$\Lambda$-continuous} whenever 
the cocycle 
\[
 \mX_{ao}(\lambda)= V_a(\lambda)\, J_{ao} \, , \qquad o\leq a, \ \lambda\in\Lambda
\] 
defined by the pair $(J,V)$ is $\Lambda$-continuous according to the Definition \ref{Aa:10}. 

We call a triple $(\pi,J,V)$ satisfying the above properties 
a \textbf{causal, covariant and $\Lambda$-continuous} representation.

To conclude we analyze what happens when the poset $K$ is simply connected. In this case because of homotopy equivalence and homotopy invariance of $J$ a causal and  covariant representation 
$(\pi,J,V)$ turns out to be  equivalent to a special class of representations called 
\textbf{Hilbert space representations} \cite{RV11}. 
To see this, assume that $K$ is simply connected, we keep fixed  an element $x$ of $K$ and for any 
$o\in K$ consider a path $p_{ox} : x \to o$. Then 
\[
 \tilde{\pi}_o\doteq\mathrm{ad}_{J_{p_{xo}}}\circ\pi_o \, , 
\]
where, recall that  $p_{xo}$ is the opposite of $p_{ox}$, see \S \ref{Aa}.
Homotopy invariance of $J$ implies that the definition does not depend of $p_{xo}$ and this implies that the inclusion on $\tilde\pi$ are implemented by the identity
\begin{equation}
\label{Ab:2}
{\tilde\pi}_a\circ j_{ao} = \tilde\pi_o \, , \qquad o\leq a \ . 
\end{equation}
In fact 
${\tilde\pi}_a\circ j_{ao} = \mathrm{ad}_{J_{p_{xa}}}\circ\pi_a \circ j_{ao}=
\mathrm{ad}_{J_{p_{xa}*(ao)}}\circ\pi_o = \mathrm{ad}_{J_{p_{xo}}}\circ\pi_o=\tilde\pi_o$. Furthermore,  if $\pi$ is causal, given $a\perp o$, $A\in\mA_a$ and $B\in\mA_o$,  we have   
\begin{align*}
{\tilde\pi}_a(A)\,{\tilde\pi}_o(B)& =J_{p_{xa}}\pi_a(A)J_{p_{ax}}
J_{p_{xo}}\pi_o(B) J_{p_{ox}}=J_{p_{xo}} J_{p_{ox}*p_{xa}}
\pi_a(A)J_{p_{ax}*p_{xo}}\pi_o(B) J_{p_{ox}}\\
& =
J_{p_{xo}}\mathrm{ad}_{J_{p_{oa}}}\big(\pi_a(A)\big)\pi_o(B) J_{p_{ox}}=
J_{p_{xo}}\pi_o(B)\mathrm{ad}_{J_{p_{oa}}}\big(\pi_a(A)\big)J_{p_{ox}}
 = {\tilde\pi}_o(B)\, {\tilde\pi}_a(A)\, , 
\end{align*}
i.e. 
\begin{equation}
\label{Ab:3}
{\tilde\pi}_a(\mA_a)\subset {\tilde\pi}_a(\mA_o)' \, , \qquad o\perp a \ . 
\end{equation}
About covariance, define  
\[
\tilde V(\lambda)\doteq J_{p_{x\lambda o}}V_o(\lambda) J_{p_{ox}} \, , \qquad \lambda\in\Lambda\ . 
\]
The definition is independent of the chosen paths by homotopy invariance of $J$. Its does not depend also on the choice of $o$:  
\begin{align*}
J_{p_{x\lambda o}}\,V_o(\lambda)\, J_{p_{ox}} & = J_{p_{x\lambda a}}\,J_{p_{\lambda ax}*p_{x\lambda o}}\,V_o(\lambda)\, J_{p_{ox}} =
J_{p_{x\lambda a}}J_{\lambda(p_{a\,o})} V_a(\lambda)\,  J_{p_{ox}} \\
& =
J_{p_{x\lambda a}}V_a(\lambda)J_{p_{a\,o}}J_{p_{ox}} =
J_{p_{x\lambda a}}\,V_a(\lambda)\, J_{p_{\lambda ax}} \  
\end{align*} 
where we use the relation $p_{\lambda ax}*p_{x\lambda o}\simeq \lambda(p_{a\,o})$.
This implies that $\tilde V$ is a unitary representation of $\Lambda$ implementing the symmetry on $\tilde\pi$
\[
\mathrm{ad}_{\tilde V(\lambda)}\circ \tilde\pi_o =
\mathrm{ad}_{J_{p_{x\lambda o}}V_o(\lambda) J_{p_{ox}}}\circ \mathrm{ad}_{J_{p_{xo}}}\circ\pi_o= 
\mathrm{ad}_{J_{p_{x\lambda o}}V_o(\lambda)}\circ\pi_o=
\mathrm{ad}_{J_{p_{x\lambda o}}}\circ\pi_{\lambda o}\circ\eta_{o,\lambda}
=\tilde\pi_{\lambda o}\circ\eta_{o,\lambda}. 
\] 
Finally, if $V$ is continuous with respect to $\Lambda$ then $\tilde V$ is a continuous as well since 
$\tilde V(\lambda)=J_{x\lambda x}V_x(\lambda)J_{p_{xx}}= J_{x\lambda x}V_x(\lambda)$. 
So $\tilde V$ is a continuous unitary representation of $\Lambda$ s.t. 
\begin{equation}
\label{Ab:4}
\mathrm{ad}_{\tilde V(\lambda)}\circ \tilde\pi_o=\tilde\pi_{\lambda o}\circ\eta_{o,\lambda}
\, ,\qquad o\in K, \ \lambda\in\Lambda \ . 
\end{equation}
We call a \textbf{causal and covariant Hilbert space representation} of a causal covariant net a pair $(\pi,V)$ satisfying the property \eqref{Ab:2},\eqref{Ab:3} and \eqref{Ab:4}.

\subsection{Covariant Cohomology}
\label{Ac}

Having established the structure of observable nets and their representations, we now connect the abstract algebraic setup of Section \ref{Aa} with the quantum field theoretic framework. To this end, we introduce a reference representation of the net -- playing the role of the vacuum representation -- which allows us to define covariant cocycles as localized equivariant cocycles taking values in the unitary group of the reference Hilbert space. A central result of this section is the construction of a continuous unitary representation of the symmetry group naturally associated with any covariant cocycle.

%\medskip       
 
\paragraph{Covariant cocycles.} 
We begin by specifying the reference representation, assuming only the essential algebraic and continuity properties required for our construction. \smallskip

The \textbf{reference representation}  of the observable net  $(\mA_K,\jmath,\nu)$ is a causal, covariant, and $\Lambda$-continuous Hilbert space representation $(\pi_0,U_0)$, where covariance is implemented by a continuous unitary representation $U_0$ of $\Lambda$ that is trivial on $\Pi$,
\begin{equation}
\label{Ac:1}
U_0(\lambda)= 1_{\mH_0}, \qquad \lambda\in\Pi\subset\Lambda \, .  
\end{equation}
Hence, $U_0$ factors through the quotient $\Lambda_0=\Lambda/\Pi$.\smallskip

We are going to introduce covariant cocycles as a $\Lambda$-continuous equivariant cocycles taking values in the unitary group of the reference Hilbert space and satisfying a localization property.
\begin{defn}
\label{Ac:2}
Given a reference representation $(\pi_0,U_0)$, a \textbf{covariant cocycle} is 
a field  $X:(o\leq a, \lambda)\mapsto X_{ao}(\lambda)$ of unitary operators of 
$\mH_0$
satisfying the equation 
\begin{equation}
\label{Ac:3}
\alpha^{-1}_{\lambda}\big(X_{\lambda a\,\lambda o}(\sigma)\big)\, X_{oe}(\lambda)= X_{ae}(\sigma\lambda),\qquad e\leq o\leq a,\ \lambda,\sigma\in\Lambda \, ,    
\end{equation} 
where $\alpha_\lambda\doteq \mathrm{ad}_{U_0(\lambda)}$. $X$ is required to be  
$\Lambda$-continuous, 
according to Definition \ref{Aa:10}, and  \textbf{localized}, namely,
\begin{equation}
\label{Ac:4}
 \mathrm{ad}_{X_{ao}(\lambda)}\circ{\pi_0}_e= {\pi_0}_e \ \ \text{for any} \ \  
 o\leq a \, , \ e\perp a \, , \ \lambda\in\Lambda \, .
\end{equation}  
\end{defn}
We denote by $Z^1_\Lambda(\mA_{\pi_0}^d)$ the set of covariant cocycles (which is in fact a $\mathrm{C}^*$-category). Here, $\mA_{\pi_0}^d$ denotes the dual net given by the correspondence 
$\mA_{\pi_0}^d : o \mapsto \left(\{{\pi_0}_e(\mA_e) \mid e\perp o\}\right)'$.
This is an isotonous and covariant net of von Neumann algebras that, in general, is not causal 
since in this section we do not assume Haag duality.
We denote the Roberts cocycle and the twisted group cocycle associated with a covariant cocycle $X$ (see \eqref{Aa:5} and \eqref{Aa:6}) by the Latin letters $z$ and $y$, respectively. Both inherit from $X$ the following localization properties:
\begin{align}
& \mathrm{ad}_{z_{ao}}\circ{\pi_0}_e = {\pi_0}_e \quad \text{for any } o\leq a\, ,\ e\perp a\, ; \label{loc:a}\\
& \mathrm{ad}_{y_a(\lambda)}\circ{\pi_0}_e = {\pi_0}_e \quad \text{for any } e\perp a\, ,\ \lambda\in\Lambda \, . \label{loc:b}
\end{align}
The properties of $K$ and homotopy invariance imply two additional relations for Roberts cocycles.
\begin{lem}
\label{Ac:5}
Given a covariant cocycle $X$,  then 
\begin{itemize}
\item[(i)] $\mathrm{ad}_{z_{p_{ao}}}\circ {\pi_0}_e= {\pi_0}_e$ for any $a,o\perp e$ and any path $p_{ao}$;
\item[(ii)] $\mathrm{ad}_{z_{p_{ao}}}\circ {\pi_0}_a = \mathrm{ad}_{z_{p_{a\tilde o}}}\circ{\pi_0}_a$ for any $o,\tilde o\perp a$ and any pair of paths 
$p_{ao}$ and $p_{a\tilde o}$.
\end{itemize}
\end{lem}
\begin{proof}
$(i)$ By property 10. of $K$ (see \S \ref{Ab}), exists $q:o\to a$ such that $q\simeq p_{ao}$ and $q\perp e$. 
By homotopy invariance and \eqref{loc:a} implies that 
$\mathrm{ad}_{z_{p_{ao}}}\circ {\pi_0}_e= \mathrm{ad}_{z_q}\circ {\pi_0}_e=
{\pi_0}_e$. 
$(ii)$ By using item $(i)$ we have  
\[
\mathrm{ad}_{z_{p_{ao}}}\circ {\pi_0}_a= 
\mathrm{ad}_{z_{p_{\tilde o a}}}\circ\mathrm{ad}_{z_{p_{\tilde o a}*p_{ao}}}\circ {\pi_0}_a
= \mathrm{ad}_{z_{p_{\tilde o a}}}\circ {\pi_0}_a. 
\]
because the path $p_{\tilde o a}*p_{ao}$ verify the property of item $(i)$.
\end{proof}

\paragraph{Representations of the symmetry group.} We prove that 
a continuous unitary representation is, up to equivalence, associated with a covariant cocycle.

In \cite{CRV24}, the existence of a unitary representation associated to a covariant cocycle was proved, relying heavily on the assumption that the poset was simply connected. This definition, however, does not extend to an arbitrary poset. Here, exploiting the fact that $\Lambda$ is simply connected, we provide a new definition that generalizes the previous one. This definition relies on the notion of poset approximation discussed in the appendix.  \smallskip 

Given $o\in K$, we define    
\begin{equation}
\label{Ac:6}
V_o(\lambda)\doteq z_{p_{[o,\lambda o]}} \, U(\lambda) \, y_o(\lambda), \qquad \lambda\in\Lambda,
\end{equation}
where $p_{[o,\lambda o]}$ denotes the \emph{poset approximation} of a curve 
$\gamma(t)o$ in $K$ defined by a continuous curve $\gamma:\lambda\to \iota$ 
in $\Lambda$ (see appendix \ref{XA}).
\begin{prop}
\label{Ac:7}
Given a covariant cocycle $X$ and $o\in K$, 
$V_o$  is a continuous unitary representation of $\Lambda$ 
changing the base point $o$ yields an equivalent representation.
\end{prop}
\begin{proof}
The  definition of $V_o$ is independent of  
the chosen curve $\gamma:\iota\to \lambda$. As shown in appendix, since 
$\Lambda$ is simply connected all such curves are homotopy equivalent and  
the corresponding poset approximations turns out to be homotopy equivalent in $K$ (Lemma \ref{XA:4}). This proves the mentioned independence because of
homotopy invariance of $z$.

For any $\lambda,\sigma\in\Lambda$ we have 
\begin{align*}
V_o(\lambda)\, V_o(\sigma) & = z_{p_{[o,\lambda o]}} \,U_0(\lambda)\, y_o(\lambda)\, 
z_{p_{[o,\sigma o]}} \, U_0(\sigma) \, y_o(\sigma) \\ 
& = 
z_{p_{[o,\lambda o]}} \,U_0(\lambda) \,U^*_0(\lambda)\,z_{\lambda(p_{[o,\sigma o]})}\, U_0(\lambda) \,y_{\sigma o}(\lambda)\,U_0(\sigma) \,y_o(\sigma)\\
&= z_{p_{[o,\lambda o]}*\lambda(p_{[o,\sigma o]})} U_0(\lambda\sigma) \,
y_{o}(\lambda\sigma)\stackrel{Lem. \ref{XA:5}(ii)}{=}
 z_{p_{[o,\lambda o]}*p_{[\lambda o,\lambda\sigma o]}} \,U_0(\lambda\sigma) \,
y_{o}(\sigma\lambda)\\
& \stackrel{Lem. \ref{XA:5}(i)}{=}z_{p_{[o,\lambda\sigma o]}} U_0(\lambda\sigma) \,
y_{o}(\lambda\sigma)= V_o(\lambda\sigma)
\end{align*}
So $V_o$ is a group morphism. So, it is enough to prove  continuity of $V_o$ at the identity $\iota$.  So, 
consider the poset approximation 
$p_{[o,\lambda o]}$. For $a > o$ we can find a connected neighborhood $\mathcal{U}$ of the identity $\iota$ such that $a>\lambda o$ for $\lambda\in\mathcal{U}$. So for any  $\lambda\in\mathcal{U}$
there is a curve $\gamma:\lambda \to \iota$ s.t. $\gamma(t)o < a$ for any $t\in[0,1]$ and we may take as a poset approximation of this curve 
the path $(o, a)*(a,\lambda o)$. By virtue of the homotopy equivalence we have 
\[
p_{[o,\lambda o]}\simeq (o, a)*(a,\lambda o) \ . 
\] 
Now, continuity follows from the continuity of covariant cocycles (see \eqref{Aa:11}).
The independence from the choice of the base point relies on \eqref{XA:4b}. 
Given $o\leq a$ using homotopy invariance of Roberts cocycles and 
the coupling relation we have 
\begin{align*}
V_a(\lambda) & = z_{p_{[a,\lambda a]}} U(\lambda) y_a(\lambda) 
\stackrel{\eqref{XA:4b}}{=} z_{(a,o)*p_{[o,\lambda o]}*(\lambda o,\lambda a)}\,U(\lambda)y_a(\lambda)\\
&= z_{(a,o)}\,z_{p_{[o,\lambda o]}}\,z_{(\lambda o,\lambda a)}U(\lambda)y_a(\lambda)=
z_{(a,o)}\,z_{p_{[o,\lambda o]}}\,U(\lambda)y_o(\lambda) z_{(o,a)}\\
& =
z_{(a,o)}\,V_o(\lambda)\,z_{(o,a)}. 
\end{align*}
Since $K$ is pathwise connected, the proof follows by iterating this argument. 
\end{proof}

We stress that the definition given here of $V_o$ generalizes that given in
\cite{CRV24}, because when the poset is simply connected $z_{p_{[o,\lambda o]}}=z_{p_{o\, \lambda o}}$ for any path $p_{o\,\lambda o}:\lambda o\to o$.  \bigskip 

An important property of covariant cohomology is that it encodes 
the notion of spin. Recall that $\Lambda$ is the universal covering of the symmetry group $\Lambda_0$ and that $U_0$ is a representation of the symmetry group $\Lambda_0$ meaning that $U_0(\lambda)=1_{\mH_0}$ for any $\lambda\in \Pi$. 
\begin{lem}
\label{Ac:8}
Given a covariant cocycle $X$, the following properties hold.
\begin{itemize}
\item[(i)] the field $y(\lambda): o\to y_o(\lambda)$ is an intertwiner 
of $(X,X)$ for any $\lambda\in\Pi$;
\item[(ii)] $y_o:\Pi\to \mU(\mH_0)$ is a group morphism s.t. 
$z_{p_{ao}} y_o(\lambda)= y_a(\lambda)z_{p_{ao}}$ for any path $p_{ao}:o\to a$,  
and if $X$ is irreducible then $y_o$ is a character of $\Pi$  and an invariant of the equivalence class of $X$.
\end{itemize}
\end{lem}
\begin{proof}
$(i)$ For any $\lambda\in\Pi$, $ \sigma\in\Lambda$ and inclusion $o\leq a$ we have 
\begin{align*}
\alpha^{-1}_\sigma\Big(y_{\sigma a}(\lambda)\Big) X_{ao}(\sigma) & = 
\alpha^{-1}_\sigma\Big(X_{\sigma a\, \sigma a}(\lambda)\Big) X_{ao}(\sigma)= 
X_{ao}(\lambda\sigma)\\
& = X_{ao}(\sigma\lambda)=
\alpha^{-1}_\iota\Big(X_{\iota a \, \iota o }(\sigma)\Big) X_{oo}(\lambda) = X_{ao}(\sigma) y_o(\lambda). 
\end{align*}
$(ii)$ In the last expression: 
if we take 
$\sigma\in\Pi$ and $a=o$ we get 
$y_o(\lambda)y_o(\sigma)= y_o(\lambda\sigma)$; if we take  $\sigma=\iota$ we get  $y_a(\lambda) z_{ao} = z_{ao} y_{o}(\lambda)$   
and this relation extends to paths as in the statement. Finally, if $X$ is irreducible, $(i)$ implies that $y_o$ is a character of $\Pi$, so the last relation implies that 
$y_o=y_a$ for any $o,a\in K$, completing the proof of $(ii)$.
\end{proof}
According to Lemma \ref{Ac:8}, 
if there is $\tau\in \Pi$ s.t. $\tau\tau= 1$ (for example 
$\Pi=\{1,-1\}$ in $SL(2,\mathbb{C})$), then 
\[
y_o(\tau)y_o(\tau)= y_o(\tau\tau)=y_o(\iota)=1 \iff y_o(\tau)=y^*_o(\tau)=y^{-1}_o(\tau) 
\]
in this case $y_o(\tau)$ decomposes as a sum of two orthogonal projections
$y_o(\tau)= E^B_o-E^F_o$ where $E^B=\frac{1+y_o(\tau)}{2}$ and  $E^F=\frac{1-y_o( \tau)}{2}$.
So, if $X$ is irreducible, since $y_o$ is a character,  
then $y_o(\tau)=\pm 1$ and 
the representation \eqref{Ac:6}, verifies 
\[
V_o(\tau)= z_{p_{[o,o]}} y_o(\tau)=\pm 1.
\]
because $p_{[o,o]}$ is equivalent to the trivial path $\iota_o$ at $o$. 

\subsection{Localized representations and the equivalence with covariant cohomology}
\label{Ad}

We conclude the abstract analysis of covariant cohomology by showing that 
covariant cocycles are equivalent to superselection sectors of the observable net 
described by localized representations.\bigskip

\begin{defn}[The selection criterion] 
\label{Ad:0}
Given the reference representation 
$(\pi_0,U_0)$,  a causal, covariant and $\Lambda$-continuous representation $(\pi,J,V)$  of the observable net is \textbf{localized} if for any $o$ and    for any $a$ s.t. $a\perp o$ there is a unitary operator 
$W_o:\mH_{\pi}\to \mH_0$ such that 
\begin{equation}
\label{Ad:1}
\mathrm{ad}_{(W_o\, J_{p_{oa}})}\circ \pi_a={\pi_0}_a \, , \qquad a\perp o \ . 
\end{equation}
where $p_{oa}$ denotes a generic path joining $a$ with $o$. 
\end{defn}
When $K$ is simply connected this criterion reduces to the well known DHR, Buchholz-Fredenhagen and Buchholz-Roberts selection criteria. We have already seen in the previous section that,  after fixing an element $x$ of $K$  and choosing a path $p_{xo}:o\to x$
for each $o\in K$, the  pair $(\tilde\pi,\tilde V)$, where $\tilde\pi_o= \mathrm{ad}_{J_{p_{xo}}}\circ \pi_o$ for 
$o\in K$ and $\tilde V(\lambda)= J_{p_{x\lambda o}}V_o(\lambda) J_{p_{ox}}$
for $\lambda\in\Lambda$,  is a causal, covariant and $\Lambda$-continuous Hilbert space representation. 
Defining $\widetilde{W}_o\doteq W_o J_{p_{ox}}$ for any  $o\in K$ we trivially have that 
\[
\mathrm{ad}_{\widetilde{W}_o}\circ \tilde\pi_a={\pi_0}_a \, , 
\qquad o\perp a \ .
\]

We now show how covariant cohomology arises from the selection criterion. 
\begin{lem}
\label{Ad:2}
Given a representation $(\pi,J,V)$ satisfying the selection criterion let
\begin{align}
\label{Ad:2a}
z^\pi_{ao}      & \doteq  W_a\, J_{ao}\, W^*_{o} \, ,  \qquad o\leq a \, , \\
\label{Ad:2b}
y^\pi_o(\lambda) &\doteq  U^*_0(\lambda)\, W_{\lambda o} \, V_o(\lambda)\, W^*_{o} \, ,  \qquad o\in K \, , \lambda\in\Lambda \ . 
\end{align}
Then $z^\pi$,$y^\pi$ are respectively a Roberts and twisted group cocycle 
satisfying the coupling relation \eqref{Aa:7}, and 
\begin{equation}
\label{Ad:2c}
X^\pi_{ao}(\lambda)\doteq y^\pi_a(\lambda)z^\pi_{ao},
\end{equation}
is a covariant cocycle. 
\end{lem}
\begin{proof}
Clearly $z^\pi$ verifies the cocycle equation. Furthermore,
using the selection criterion \eqref{Ad:1} for any $o\leq a$ and $e\perp a$ 
\begin{align*}
\mathrm{ad}_{z^\pi_{ao}}\circ{\pi_0}_e &= 
\mathrm{ad}_{(W_a\,J_{ao}\,W^*_{o})}\circ {\pi_0}_e \\
& =
\mathrm{ad}_{(W_a\,J_{ao}\,W^*_{o})}\circ \mathrm{ad}_{(W_o\,J_{p_{oe})}}{\pi}_e =
\mathrm{ad}_{(W_a\,J_{(ao)*p_{oe}})}\circ {\pi}_e
= {\pi_0}_e \, ,
\end{align*}
and this proves that $z^\pi$ is localized \eqref{loc:a}. \smallskip

The next steps are to prove that $y^\pi$ is localized twiste group cocycle and that 
$y^\pi$ and $z^\pi$ satisfy the coupling relation. We shall use, without citing explicitly,  
several times the covariance property of $(\pi,J,V)$, \S \ref{Ab}. Using the fact that $U_0$ is a representation of $\Lambda$ for any $o$ and $\lambda,\sigma$ we have 
\begin{align*}
\alpha^{-1}_{\lambda}\big(y^\pi_{\lambda o}(\sigma)\big)\,  y^\pi_o(\lambda) 
& = U^*_0(\lambda) \Big(U^*_0(\sigma) W_{\sigma \lambda o} V_{\lambda o}(\sigma) W^*_{\lambda o}\Big) U_0(\lambda) U^*_0(\lambda)  W_{\lambda o} V_o(\lambda)W^*_{o} \\
&=U^*_0(\sigma\lambda)W_{\sigma \lambda o} V_{\lambda o}(\sigma) V_o(\lambda)W^*_{o}= U^*_0(\sigma\lambda)W_{\sigma \lambda o}  V_o(\sigma\lambda)W^*_{o}\\
& = y^\pi_o(\sigma\lambda) \ . 
\end{align*}
so $y^\pi$ verifies the group cocycle equation. For any $o\perp a$ and $\lambda$,  by the selection criterion \eqref{Ad:1} we have
\begin{align*}
\mathrm{ad}_{y^\pi_o(\lambda)}\circ {\pi_0}_a & = 
\mathrm{ad}_{(U^*_0(\lambda)\cdot W_{\lambda o} \cdot V_o(\lambda)\cdot W^*_{o})}\circ 
{\pi_0}_a
= \mathrm{ad}_{U^*_0(\lambda)}\circ\mathrm{ad}_{ W_{\lambda o}}\circ 
\mathrm{ad}_{V_o(\lambda)}\circ 
\mathrm{ad}_{W^*_{o}}\circ {\pi_0}_a\\
& = \alpha^{-1}_{\lambda}\circ\mathrm{ad}_{ W_{\lambda o}}\circ 
\mathrm{ad}_{V_o(\lambda)}\circ \mathrm{ad}_{J_{p_{oa}}}\circ \pi_a
 = \alpha^{-1}_{\lambda}\circ\mathrm{ad}_{W_{\lambda o}}\circ 
\mathrm{ad}_{J_{\lambda(p_{oa})}}\circ \mathrm{ad}_{V_a(\lambda)}\circ \pi_a\\
&  = \alpha^{-1}_{\lambda}\circ\mathrm{ad}_{ (W_{\lambda o}J_{\lambda(p_{oa})})}\circ\pi_{\lambda a}\circ \eta_{a,\lambda}
 = \alpha^{-1}_{\lambda}\circ{\pi_0}_{\lambda a}\circ  \eta_{a,\lambda} = {\pi_0}_a \, , 
\end{align*}
and this proves that $y^\pi$ is localized \eqref{loc:b}. Furthermore for any $o\leq a$ and $\lambda$ we have 
\begin{align*}
y^\pi_a(\lambda)\, z^\pi_{ao} & = U^*_0(\lambda)\,W_{\lambda a}\, V_a(\lambda)\, W^*_a\,  W_a\, J_{ao}\,W^*_{o} 
 = U^*_0(\lambda)\,W_{\lambda a }\, V_a(\lambda)\, J_{ao}\,W^*_{o} \\
 & \stackrel{5.}{=} 
 U^{*}_0(\lambda)\,W_{\lambda a}\, J_{\lambda a\,\lambda o}\, V_{o}(\lambda)\, W^*_{o}\\
& = U^*_0(\lambda)\,W_{\lambda a}\, J_{\lambda a\,\lambda o} \,W^*_{\lambda o }\, U_0(\lambda)\,U_0^*(\lambda)\,W_{\lambda o }V_{o}(\lambda)\, W^*_{o}
 =\alpha^{-1}_\lambda\big(z^\pi_{ao}\big) \,y^\pi_o(\lambda) \ . 
\end{align*}
So $z^\pi$ and $y^\pi$ verify the coupling relation \eqref{Aa:7}. 
So, Proposition \ref{Aa:8} implies that $X^\pi$ verifies equation 
\eqref{Aa:2} and is localized \eqref{Ac:8}. It remains to prove $\Lambda$-continuity. Given an inclusion $o<a$ observe that 
\begin{align*}
X^\pi_{\lambda^{-1}ao}(\lambda)& = y^\pi_{\lambda^{-1}a}(\lambda)\,
z^\pi_{\lambda^{-1}a o}= \Big(U^*_0(\lambda)W_a V_{\lambda^{-1}a}(\lambda)
W^*_{\lambda^{-1}a}\Big) \Big(W_{\lambda^{-1}a} J_{\lambda^{-1}ao} W^*_o\Big)\\
&=U^*_0(\lambda)W_a\Big( V_{\lambda^{-1}a}(\lambda)\,J_{\lambda^{-1}ao}\Big)
W^*_o
\end{align*}
and the $\Lambda$-continuity follows from that of the representation 
(see Section
\ref{Ab}). Hence $X^\pi$ is a covariant cocycle. 
\end{proof}

We now prove the converse: any covariant cocycle defines a 
representation satisfying the Selection Criterion \eqref{Ad:0}.

\begin{lem}
\label{Ad:3}
Let $X$ a  covariant cocycle. Define 
\begin{itemize}
\item[] $\pi^X_a\doteq \mathrm{ad}_{z_{p_{a\tilde a}}}\circ {\pi_0}_a$  for any $a$ with $\tilde a \perp a$ and  $p_{a\tilde a}:\tilde a\to a$;
\item[] $J^X_{ao}\doteq z_{ao}$ for any inclusion  $o\leq a$; 
\item[] $V^X_{o}(\lambda)\doteq U_0(\lambda)\, y_o(\lambda)$ for any $o$ and $\lambda\in\Lambda$.  
\end{itemize}
Then the triple $(\pi^X,J^X,V^X)$ is a
representation satisfying the Selection Criterion \ref{Ad:0}.
\end{lem}
\begin{proof}
By  Lemma \ref{Ac:5}$(ii)$  the definition of $\pi^X_a$ is independent of the choice 
of $\tilde a\perp a$ and of the choice of the path $p_{a\tilde a}$. 
Consider now an inclusion $o\leq a$. Let $\tilde o\perp o$  and take $\tilde a \perp a$. Clearly
$\tilde a\perp o$ and 
\[
\mathrm{ad}_{z_{p_{o\tilde o}}}\circ {\pi_0}_o \stackrel{Lem. \ref{Ac:5}(ii)}{=}
\mathrm{ad}_{z_{p_{o\tilde a}}}\circ {\pi_0}_o  =
\mathrm{ad}_{z_{p_{o\tilde a}}}\circ {\pi_0}_a\circ \jmath_{ao}
\]
then 
\begin{align*}
\mathrm{ad}_{J^X_{ao}}\circ \pi^X_o & = \mathrm{ad}_{z_{ao}}\circ  \mathrm{ad}_{z_{p_{o\tilde o}}}\circ {\pi_0}_o =
\mathrm{ad}_{z_{ao}}\circ  \mathrm{ad}_{z_{p_{o\tilde a}}}\circ {\pi_0}_a\circ \jmath_{ao} \\
& = \mathrm{ad}_{z_{(ao)*p_{o\tilde a}}}\circ {\pi_0}_a\circ \jmath_{ao} 
\stackrel{Lem. \ref{Ac:5}(ii)}{=} \mathrm{ad}_{z_{p_{a\tilde a}}}\circ {\pi_0}_a\circ \jmath_{ao}
= \pi^X_a\circ\jmath_{ao} \ .  
\end{align*}
So $\pi^X$ and $J^X$ define a (net) representation (see Section \ref{Ab}).
 
We now prove causality. Given $a\perp o$ take a path $q_{ao}:o\to a$. By the observation following property 9. of $K$ there exists  an element $e\perp a,o$. Choose paths  $p_{ae}:e\to a$ and  $p_{oe}:e\to o$. Then for any $A\in\mA_a$ and $B\in\mA_o$ we have 
\begin{align*}
\mathrm{ad}_{J^X_{q_{oa}}}\big(\pi^X_a(A)\big)\,\pi^X_o(B)= 
z_{q_{oa}*p_{ae}}{\pi_0}_a(A)z_{p_{ea}*q_{ao}*p_{oe}}\,
{\pi_0}_o(B)z_{p_{eo}}
\end{align*} 
By localization of Roberts cocycle and causality of the reference representation we have
\begin{align*}
z_{q_{oa}*p_{ae}}&{\pi_0}_a(A) z_{p_{ea}*q_{ao}*p_{oe}}\,
{\pi_0}_o(B)z_{p_{eo}}  =\\
& \stackrel{Lem.\ref{Ac:5}(i)}{=} 
z_{q_{oa}*p_{ae}}z_{p_{ea}*q_{ao}*p_{oe}}\,{\pi_0}_a(A) 
{\pi_0}_o(B)z_{p_{eo}} 
=
z_{p_{oe}}{\pi_0}_a(A){\pi_0}_o(B)z_{p_{eo}} \\ & \stackrel{\eqref{Ab:3}}{=} z_{p_{oe}}{\pi_0}_o(B) {\pi_0}_a(A)z_{p_{eo}} = \pi^X_o(B)\, z_{p_{oe}}{\pi_0}_a(A)z_{p_{eo}} 
\\
& =
 \pi^X_o(B)\, z_{q_{oa}}z_{q_{ao}*p_{oe}}{\pi_0}_a(A)z_{p_{eo}}  =  \pi^X_o(B)\, z_{q_{oa}}\, \big(z_{q_{ao}*p_{oe}}{\pi_0}_a(A)z_{p_{eo}*q_{oa}}\big) z_{q_{ao}}  \\
&= \pi^X_o(B)\, z_{q_{oa}}\,\pi^X_a(A)\, z_{q_{ao}} =
\pi^X_o(B)\, \mathrm{ad}_{J^X_{q_{oa}}}\big(\pi^X_a(A)\big) 
\end{align*} 

Hence the representation is causal:
\[
\mathrm{ad}_{J^X_{q_{oa}}}\big(\pi^X_a(A)\big)\,\pi^X_o(B)=
\pi^X_o(B)\, \mathrm{ad}_{J^X_{q_{oa}}}\big(\pi^X_a(A)\big)  \ .
\]
We now have to prove covariance. 
For any $a$ and $\lambda$, the coupling relation and the localization of the twisted group cocycle imply that  
\begin{align*}
\mathrm{ad}_{V^X_a(\lambda)}\circ \pi^X_a & = \mathrm{ad}_{U_0(\lambda)\, y_a(\lambda)}\circ \mathrm{ad}_{z_{p_{a\tilde a}}}\circ {\pi_0}_a  
= \mathrm{ad}_{(U_0(\lambda)\, y_a(\lambda)\,z_{p_{a\tilde a}})}\circ {\pi_0}_a \\ 
& \stackrel{\eqref{Aa:7}}{=} \mathrm{ad}_{(z_{\lambda (p_{a\tilde a})}\,U_0(\lambda)\,y_{\tilde a}(\lambda))}\circ {\pi_0}_a =
\mathrm{ad}_{(z_{\lambda (p_{a\tilde a})}\,U_0(\lambda))}\circ\mathrm{ad}_{y_{\tilde a}(\lambda)}\circ {\pi_0}_a \\
& \stackrel{\eqref{loc:b}}{=} \mathrm{ad}_{(z_{\lambda (p_{a\tilde a})}\,U_0(\lambda))}\circ{\pi_0}_a = 
\mathrm{ad}_{z_{\lambda (p_{a\tilde a})}}\circ{\pi_0}_{\lambda a}\circ\eta_{a,\lambda}
= \pi^X_{\lambda a}\circ \eta_{a,\lambda} \ . 
\end{align*}
By a direct computation, for any $o$ and $\lambda,\sigma$, using the 
 cocycle equation of $y$ we have 
\begin{align*}
V^X_{\sigma o}(\lambda) V^X_o(\sigma) &= U_0(\lambda)\, y_{\sigma o}(\lambda) U_0(\sigma) y_o(\sigma)\\
& = 
U_0(\lambda\sigma)\, \alpha^{-1}_{\sigma}\big(y_{\sigma o}(\lambda)\big)\, y_o(\sigma)=
U_0(\lambda\sigma) y_o(\lambda\sigma)= V^X_{o}(\lambda\sigma) \ . 
\end{align*}
For any inclusion $o\leq a$ and any $\lambda$ we have  
\[
V^X_a(\lambda)J^X_{ao}  = U_0(\lambda)\, y_a(\lambda) z_{ao}\stackrel{\ref{Aa:7}}{=} U_0(\lambda)\alpha^{-1}_{\lambda}(z_{\lambda a\, \lambda o}) y_o(\lambda)= 
z_{\lambda a\,\lambda o} U_0(\lambda) y_o(\lambda)= J^X_{\lambda a\,\lambda o} V^X_o(\lambda)  
 \, . 
\] 
This proves that the triple $(\pi^X,J^X,V^X)$ is also a covariant representation. 
Furthermore, given an inclusion $o<a$ and $\lambda$ s.t. $\lambda o\leq a$ 
we have 
\[
J^X_{a\lambda o}\,V^X_o(\lambda)= z_{a\lambda o}\,U_0(\lambda)\, y_o(\lambda) 
\]
so, $\Lambda$-continuity of the representation follows from that of $X$. 
Finally, this representation satisfies the selection criterion:  given $o$, for any $a\perp o$ and any path $p_{oa}$ we have 
\[
\mathrm{ad}_{J^X_{p_{oa}}}\circ \pi^X_a = \mathrm{ad}_{z_{p_{oa}}}\circ \mathrm{ad}_{z_{p_{a\tilde a}}}\circ {\pi_0}_a \stackrel{Lem.\ref{Ac:5}(ii)}{=}
\mathrm{ad}_{z_{p_{oa}}}\circ \mathrm{ad}_{z_{p_{ao}}}\circ {\pi_0}_a={\pi_0}_a 
\]
where, since $o\perp a$,  we  took $o$ instead of $\tilde a$ and the path $p_{ao}$ opposite to 
$p_{oa}$. 
\end{proof}
Using these two lemma we have
\begin{thm}
\label{Ad:4}
The mappings 
\[
(\pi,J,V)\mapsto X^\pi  \ \ \text{and} \ \  X\mapsto (\pi^X,J^X,V^X)
\]
defined respectively in Lemma \ref{Ad:2} and in Lemma \ref{Ad:3} 
establish, up to unitary equivalence, a 1-1 correspondence between 
continuous unitary representations satisfying the selection criterion and continuous and localized covariant cocycles.
\end{thm}
\begin{proof}
We show that these two mapping are, up to unitary equivalence, one the inverse of the other. Given a covariant cocycle $X$ we have  
\[
z^{\pi^X}_{ao}=  J^X_{ao} = z_{ao} \ \ \text{ and } \ \ 
y^{\pi^X}_o(\lambda)= U^*_0(\lambda) V^X_o(\lambda) =y_o(\lambda). 
\]
Conversely, given a repesentation $(\pi,J,V)$ satisfying the selection criterion we have 
\[
\pi^{X^\pi}_a=\mathrm{ad}_{z^\pi_{a\tilde a}}\circ {\pi_0}_a=
\mathrm{ad}_{W_aJ_{p_{a\tilde a}}W^*_{\tilde a }}\circ {\pi_0}_a 
\stackrel{\eqref{Ad:1}}{=} \mathrm{ad}_{W_a}\circ \pi_a  \, , 
\]
\[
J^{X^\pi}_{ao}= z^{\pi}_{ao}= W_a J_{ao} W^*_o \ \ \text{ and } \ \ 
V^{X^\pi}_{o}(\lambda)= U_{o}(\lambda)y^\pi_o(\lambda) = W_{\lambda o} V_o(\lambda) W^*_o \ . 
\]
Hence the field $o\mapsto W_o$ is a unitary intertwiner between 
$(\pi^{X^\pi}, J^{X^\pi},V^{X^\pi})$ and $(\pi,J,V)$,   completing the proof.
\end{proof}
Although we have chosen not to use the language of category theory in this work, it is worth noting that the above result establishes an equivalence of categories between covariant cocycles and representations satisfying the selection criterion.

\section{Covariant cocycles in field nets}
\label{B}

In this section we construct covariant cocycles starting from field nets.
We show how covariant cocycles with non-trivial topological content,
and therefore their net representations, 
arise in correspondence of connections taking values both in the gauge group
and in additional symmetries of the observable net.
Then we will focus on the leptonic field carrying the 
action of the electroweak gauge group $\bU(1) \times \bSU(2)$, 
with ambient spaces the globally hyperbolic spacetimes modeling the basic features of
the Aharonov-Bohm type effect (\emph{Dirac strings}).
%
%Details on the non-covariant case can be found in \cite{DRV20,Vas19}.

\medskip

Throughout this section, $K$ denotes the $\Lambda$-poset of diamonds of 
the globally hyperbolic spacetime $\mM$.
Let $\mH^c$ be a Hilbert space, $\mF_o \subset \mB(\mH^c)$, $o \in K$,
a field net of von Neumann algebras, and $\beta : G \to \Aut\mF$ the gauge action, unitarily implemented and 
with fixed-point net $\mA$.
The spacetime symmetry $\alpha : \Lambda \to \Aut \mF$,
$\alpha = \ad U^c$, is defined by the unitary representation 
$U^c : \Lambda \to \mU(\mH^c)$.
Since we are dealing with a field net, that may contain fields with 
half-integer or exotic spin, we assume that $\Lambda$ \emph{is connected 
and simply connected} in analogy with the Minkowski space 
($\bR^4 \rtimes \bSL(2,\bC)$).
Following the standard assumption that gauge and spacetime symmetries
commute, we take for granted that
$\alpha_\lambda \circ\beta_g  =  \beta_g \circ\alpha_\lambda$
for all 
$g \in G$, $\lambda \in \Lambda$.
We assume that there is a grading $\kappa \in G \cap G'$, 
$\kappa^2 = 1$, determining the bosonic ($\kappa$-invariant) and fermionic
components of $\mF$. The $G$-fixed-point Hilbert subspace $\mH_0 \subset \mH^c$ is stable both under the 
action of $\mA$ and $\Lambda$, therefore the reference representation 
$\pi_0 : \mA \to \mB(\mH_0)$ is defined. 
Finally, on the basis of standard results
on field algebras, we assume that for any $o \in K$ and finite-dimensional
representation $\brho : G \to \bU(d)$ there is a Doplicher-Roberts-Cuntz
multiplet of isometries $\psi(o) = \{ \psi_k(o) \}$ such that
\[
\psi_h(o)^*\psi_k(o) = \delta_{hk}
\ \, , \ \ 
\sum_h \psi_h(o) \psi_h(o)^* = 1
\ \, , \ \ 
\beta_g(\psi_k(o)) = \sum_i \brho_{ik}(g) \psi_i(o)
\, ,
\]
where the matrices $(\brho_{ik}(g))$ are independent of $o$. 
The multiplets $\psi(o)$ define the localized morphisms
\begin{equation}
\label{eq.inn-end}
\sigma_o(A) \, \doteq \, \sum_k \psi_k(o) A \psi_k(o)^* 
\ \, , \ \ 
A \in \mA \, .
\end{equation}
With this input, we define 
\begin{equation}
\label{eq.hol.coc.new}
\bar{X}_{ao}(\lambda) \, \doteq \, 
\sum_k \alpha_\lambda^{-1}(\psi_k(\lambda a)) \, \psi_k(o)^* \, .
\end{equation}
The properties that $\bar{X}_{ao}(\lambda)$ is unitary, localized in $a$, $G$-invariant,
and that $\bar{X}$ fulfills the defining relations of a covariant cocycle,
easily follow by inspection, as well as the fact that $\pi \doteq \pi_0 \circ\sigma_o$ is up to unitary equivalence 
the representation defined in the sense of Lemma \ref{Ad:3}.
To prove continuity, it suffices to check that we can pick 
$\psi_k(\lambda a)$ varying continuously in 
$\lambda \in \Lambda$ for all $a \in K$. 
This is automatic if the stabilizers 
$\Lambda_a \doteq \{ \lambda \in \Lambda : \lambda a = a \}$
are trivial, in fact it suffices to set 
$\psi_k(\lambda a) \doteq \alpha_\lambda(\psi_k(a))$.
When $\Lambda_a$ is not trivial, we must look for ad hoc constructions,
as we shall see in Example \ref{ex.mink} and Remarks \ref{rem.sc},\ref{rem.hc}
in the setting of Minkowski space where, however, we can always construct 
continuous families $\psi_k(\lambda a) \doteq \alpha_\lambda(\psi_k(a))$
for translations $\lambda \in \bR^4$ 
(the translation action has trivial stabilizers).

\paragraph{Covariant cocycles and connections.}
To get covariant cocycles in $\mA$ with non-trivial holonomy, 
we formalize in terms of covariant cohomology of $K$ some notions of 
differential geometry. 
Let $G$ be a compact Lie group (that may be not necessarily the gauge group). We consider a continuous equivariant $G$-cocycle 
$\btau = (\zeta,\upsilon)$ with trivial morphism from $\Lambda$ into $G$, 
so that 
\begin{equation}
\label{eq.lambda.coc.n}
\zeta_{eo} \, = \, \zeta_{ea} \zeta_{ao} 
\ \, , \ \ 
\upsilon_o(\sigma\lambda) \, = \, 
\upsilon_{\lambda o}(\sigma) \upsilon_o(\lambda) 
\ \, , \ \ 
\upsilon_{a}(\lambda) \, \zeta_{ao} \, = \, \zeta_{\lambda (ao)} \, \upsilon_o(\lambda)
\end{equation}
for all $o \subseteq a \subseteq e$ and $\sigma , \lambda \in \Lambda$.
The \emph{holonomy group} of $\zeta$ over a fixed $a \in K$ is given by 
$\Hol_a(\zeta) \doteq \{ \zeta_p : p : a \to a \} \subseteq G$, 
and we set $G_\zeta \doteq \Hol_a(\zeta)' \cap G$.
In Appendix \S \ref{app.Pbundle} we show that the notion of continuous 
covariant $G$-cocycle is equivalent to the one of a flat connection 
$A$ on a principal $G$-bundle $\mP$, provided that a covariant 
choice of reference points
$x_o \in o$, $x_{\lambda o} = \lambda x_o$, 
$o \in K$, $\lambda \in \Lambda$,
is given. In few words, it goes this way: we pick curves 
$\gamma(x_{a},x_o) : x_o \to x_{a}$, 
$\supp(\gamma(x_{a},x_o)) \subset a$,
$o \subseteq a$, 
and
$\gamma(\hat{\lambda},x_o)(t) \doteq \hat{\lambda}(t)x_o$,
where $\hat{\lambda} : \iota \to \lambda$ is a curve in $\Lambda$;
then, in the local chart of $\mP$ over $a$ we have
\begin{equation}
\label{eq.PexpA}
\zeta_{ao} \, = \, \mP\exp\int_{\gamma(x_{a},x_o)} A_{a} 
\ \ \, , \ \ \ 
\upsilon_o(\lambda) \, = \, 
\mP\exp\int_{\gamma(\hat{\lambda},x_o)} A_{a} 
\, , 
\end{equation}
where $A_{a}$ is the local representative of $A$ over $a$ 
(see the proof of Proposition \ref{prop.cont.conn}).
The Ambrose-Singer theorem implies
\begin{equation}
\label{eq.AS.n}
\upsilon_o(\lambda) , \zeta_{ao} \in \Hol_a(\zeta) \ \ \, , \ \ \ g \, \zeta_{ao} \, = \, \zeta_{ao} g
 \, , \qquad 
 o \subseteq a \, , \ \lambda \in \Lambda\, , \ g \in G_\zeta
\, ,
\end{equation}
where we used the fact that by construction the holonomy of $A$
based on $x_a$ coincides with $\Hol_a(\zeta)$
{\footnote{
Alternatively, we may take $\zeta$ and apply the Ambrose-Singer theorem 
for posets \cite[Theorem 4.19]{RR06} to get an equivalent 
$\Hol_a(\zeta)$-cocycle $\zeta'$, and finally define 
$\upsilon_o(\lambda) \doteq \zeta_{p_{[o,\lambda o]}}$
where $p_{[o,\lambda o]}$ is the path (\ref{Ac:6})
approximating $\gamma(\hat{\lambda},x_o)$. 
}}
(note that by (\ref{eq.fb.05}) $\upsilon_o(\lambda)$ is a parallel
transport by means of a connection $A$, that can be picked with 
values in $\Hol_a(\zeta)$ by the Ambrose-Singer theorem).
The next Lemma, whose elementary proof is omitted, 
gives a sufficient condition to get a covariant choice 
$\{ x_{\lambda o} = \lambda x_o \}$:
\begin{lem}
\label{lem.cov-points}
Let $a \in K$. 
Assume that there is $x_a \in a$ invariant under the action of 
the stabilizer $\Lambda_a$. 
Then there is a covariant choice $x_o \in o$, $\lambda x_o = x_{\lambda o}$,
well-defined for any $o \in \Lambda a$.
If for any orbit $\Lambda a'$ there is such a $\Lambda_{a'}$-invariant point
$x_{a'} \in a'$, then there is a covariant choice defined on the whole $K$.
\end{lem}

%\begin{proof}
%Let $o = \lambda a \in \Lambda a$, then we set $x_o \doteq \lambda x_a$. 
%To check that $x_o$ is well-defined, we note that if $o = \lambda'a$ then
%$\lambda^{-1}\lambda'a = a$, that is, $\lambda^{-1}\lambda' \in \Lambda_a$;
%therefore if $x' \doteq \lambda'x_a$ with $\lambda'a = o$ then 
%%
%$x' = \lambda \lambda^{-1}\lambda'x_a = \lambda x_a = x_o$.
%%
%Thus we have a family $x_o \in o$, $o \in \Lambda a$; 
%given $x_o = \lambda x_a$ we compute
%%
%$\lambda' x_o = \lambda' \lambda x_a = x_{\lambda'\lambda a} = x_{\lambda'x_o}$,
%%
%concluding that the family $\{ x_o , o \in \Lambda a \}$ is covariant. 
%Assuming that for any orbit $\Lambda a'$ there is a $\Lambda_{a'}$-invariant
%$x_{a'} \in a'$, we can iterate the above argument and the Lemma is proved. 
%\end{proof}

\begin{ex}
\label{ex.mink}
Let $K$ be the poset of double cones in the Minkowski space $\bR^4$. 
Then $\Lambda = \bR^4 \rtimes \bSL(2,\bC)$, $a \in K$ has stabilizer
$\Lambda_a \simeq \bSU(2)$ (that covers $\bSO(3)$),
and the centre $x_a \in a$ is $\Lambda_a$-invariant, therefore $\bR^4$ admits
a covariant choice $x_{\lambda a} = \lambda x_a$. 
Let now $\psi_a \in \mF_a$; our aim is to show that there exists a family 
$\psi_{\lambda a} \in \mF_{\lambda a}$, $\lambda \in \Lambda$, continuous in 
$\lambda$. 
The difficulty is that, by naively setting 
$\psi_{\lambda a} \doteq \alpha_\lambda(\psi_a)$,
we face an ambiguity because $\alpha_\sigma(\psi_a)$ need not
equal $\psi_a$ for $\sigma \in \Lambda_a$.
To fix ideas, we fix a referent point $z\doteq(1,0,0,0)$ and consider a double 
cone  $o$ whose base is the 3-ball in the hyperplane $x^0=1$ of radius $r>0$ centered at $z$. Note that both $o$ and $z$ have the same stabilizer 
$\Lambda_o=\bSU(2)$  and that, by varying $r$, every double cone in $K$ belongs to the $\Lambda$-orbit of such a double cone.
Now, using the vector action of $\bSL(2,\bC)$ on $\bR^4$, we write $\lambda = (y,\vartheta)$ with $y \in \bR^4$ and $\vartheta \in \bSL(2,\bC)$ so that $\lambda x = y + \vartheta x$, and consider the continuous mapping
\footnote{Technically, $\varsigma$ is a global continuous cross-section of the principal bundle 
$\bSL(2,\bC) \to \bSL(2,\bC)/\Lambda_a \simeq \sH_a$(Joos' boost section).}
\[
\varsigma(x) \doteq 
(x^\mu x_\mu)^{-1/2}
\left(
\begin{array}{cc}
x^0 + x^3 & x^1 - ix^2  \\
x^1 + ix^2 & x^0 - x^3
\end{array}
\right)^{1/2} \in \bSL(2,\bC)
\ \, , \ \ \forall x , \ 
(x^\mu x_\mu)>0
\, .
\]
By construction, $\varsigma(\vartheta z) z = \vartheta z$ that amounts 
to $\sigma \doteq \vartheta^{-1}\varsigma(\vartheta x_o) \in \Lambda_o$ and this implies $\sigma o = o$. Thus
$\varsigma(\vartheta z) o = \vartheta \sigma o = \vartheta o$
and therefore 
$ (y, \varsigma(\vartheta z)) o = (y, \vartheta) o = \lambda o$.
We now define 
\[
\psi_{\lambda o} \doteq \alpha_{(y,\varsigma(\vartheta z))}(\psi_o)
\in \mF_{\lambda o} \, .
\]
This map is continuous in $\lambda$ and free from the $\Lambda_a$-ambiguity: indeed, if $(y',\vartheta')a = (y,\vartheta)a$, then comparing the centres gives $y' + \vartheta' z = y + \vartheta z$, and in particular for $y'=y$ and $\vartheta' = \vartheta \sigma$ ($\sigma \in \Lambda_a$) we have $\vartheta' z = \vartheta z$, so $(y', \varsigma(\vartheta' z)) = (y, \varsigma(\vartheta z))$.
Finally, this implies that 
\[
\psi_{\lambda a}= \alpha_{(y,\varsigma(\vartheta z))}(\psi_a) \, , 
\qquad  a\in K \, , \ \lambda= (y,\vartheta)\in\Lambda \, , 
\]
and that we can construct cocycles continuous in $\Lambda$ by using 
the expression (\ref{eq.hol.coc.new}).
\end{ex}

\begin{rem}[Spacelike cones]
\label{rem.sc}
Let $K$ be the poset of spacelike cones in $\bR^4$ \cite{DR90,BF82},
so that $\Lambda = \bR^4 \rtimes \bSL(2,\bC)$.
A spacelike cone $a$ is stabilized by the rotations leaving the axis of $a$
invariant. So the stabilizer is $\Lambda_a \simeq \bU(1)$,
that covers $\bSO(2)$ and is given by the group, say $\bU(1)_2$, 
of diagonal matrices ${\mathrm{diag}}(e^{i\theta},e^{-i\theta})$,
$\theta \in \bR$. 
We pick $x_a \in a$ as the apex of $a$. Of course $x_a$ is 
$\Lambda_a$-invariant, therefore we have a covariant choice 
$x_{\lambda a} = \lambda x_a$.
Using the well-known homeomorphisms 
$\bSL(2,\bC) \simeq \bSU(2) \times \bR^3 \simeq S^3 \times \bR^3$,
and the fact that $S^1 \simeq \bU(1)_2 \subset \bSU(2)$, we find that the
quotient map 
$\bSL(2,\bC) \to \bSL(2,\bC)/\bU(1)_2$
is homotopic to the Hopf bundle $S^3 \to S^3/S^1 \simeq S^2$, 
that is non-trivial \cite[Proposition 4.25]{Hat}.
Therefore we cannot construct the mapping $\varsigma$ of the previous
 Example to get the desired continuous family $\psi_{\lambda a}$. 
On the other hand, (\ref{eq.hol.coc.new}) is continuous with respect to
translations. Therefore considering the (Poincar\'e covariant) 
reference representation $\pi_0$ with the localized morphism $\sigma_o$ (\ref{eq.inn-end}), 
we get the representation $\pi \doteq \pi_0 \circ\sigma_o$
that is translation covariant and with finite statistical dimension $d$.
Thus, under the hypothesis that the split property holds for 
$\pi(\mA)$, we have that $\pi$ is Poincar\'e covariant \cite{GL92}.
\end{rem}

\begin{rem}[Hypercones]
\label{rem.hc}
Let $K$ be the poset of hypercones in the lightcone $V_+$ \cite{BR14}.
Since time/light vectors are preserved by $\bSL(2,\bC)$, but not by 
translations, we have $\Lambda = \bSL(2,\bC)$. 
The stabilizer $\Lambda_a$ of $a \in K$ preserves the (timelike) 
apex $x_a$, therefore $\Lambda_a \subseteq \bSU(2)$ and preserves any 
$a_t \doteq a \cap \{ x_0=ct \}$, $t > 0$; 
moreover, each $a_t$ is preserved by rotations around the axis $\hat{x}_a$
of the hyperbolic cone providing the base of $a$. 
We conclude that $\Lambda_a$ is given by rotations around $\hat{x}_a$,
therefore $\Lambda_a \simeq \bU(1)$. 
It is easily seen that picking the apex $x_a \in a$, we get a covariant choice
$x_{\lambda a} = \lambda x_a$.  
However, as in the previous example, we cannot construct the section
$\varsigma$ to get the desired continuous family $\psi_{\lambda a}$. 
We refrain from going into details, since in QED,
the main application of superselection structures based on hypercones,
the Lorentz symmetry is spontaneously broken in charged sectors 
\cite{Buc82G,FMS79A}. Instead, the translation action is recovered by extending
the initial observable net from $V_+$ to $\bR^4$ \cite{BR14}. 
\end{rem}

\paragraph{Gauge invariant cocycles.}
We now apply the previous geometric results to the construction of 
topologically non-trivial covariant cocycles. 
We start by considering gauge invariant Cuntz multiplets
$W(o) \subset \mA_o$, $o \in K$. 
That these multiplets exist can be deduced by the $\mathrm{III}_1$-type 
property of the von Neumann algebras $\mA_o$. 
We then consider a continuous, $\bU(d)$-covariant cocycle $\btau$  
where $d$ is the rank of $W(o)$, so that we may regard
$\btau_{ao}(\lambda)$ as linear mappings on 
$h(o) \doteq {\mathrm{span}}W(o)$ preserving the scalar product 
$\lb W,W'\rb \doteq W^*W'I$, $W,W' \in h(o)$,
and fulfilling
\begin{equation}
\label{eq.taucoc}
\btau_{eo}(\sigma\lambda) \, = \, 
\btau_{\lambda(ea)}(\sigma) \, \btau_{ao}(\lambda) 
\, , \qquad  
o \subseteq a \subseteq e 
\, , \ 
\sigma,\lambda \in \Lambda 
\, .
\end{equation}
Then we define
\begin{equation}
\label{eq.inv.coc}
X_{ao}(\lambda) \, = \, 
\sum_k 
\alpha_\lambda^{-1}(W_k(\lambda a)) (\btau_{ao}(\lambda) W_k(o))^* \, .
\end{equation}
The so-obtained operator $X_{ao}(\lambda) \in \mU\mA_a$ is 
obviously gauge-invariant.
To check the cocycle relations, we compute
\begin{align*}
\alpha_\lambda^{-1}& (X_{\lambda(ea)}(\sigma)) \, 
X_{ao}(\lambda)
\ = \\ 
& = \sum_{hk} 
\alpha_{\sigma\lambda}^{-1} (W_h(\sigma\lambda e)) 
\, 
\alpha_\lambda^{-1}
(((\tau_{\lambda(ea)}(\sigma)W_h(\lambda a))^* 
\, 
W_k(\lambda a)) 
\, 
(\btau_{ea}(\lambda) W_k(o))^* \, ,
\end{align*}
and focus on the term
\begin{align*}
\alpha_\lambda^{-1}
(((\btau_{\lambda(ea)}& (\sigma)W_h(\lambda a))^* 
\, 
W_k(\lambda a)) 
\, 
(\btau_{ea}(\lambda) W_k(o))^* 
\, = \\ 
&  
= \sum_{ij} \, 
\ovl{\btau_{\lambda(ea)}(\sigma)_{hi}} \ 
\ovl{\btau_{ea}(\lambda)_{kj}} \ 
\alpha_\lambda^{-1}(
V_i(\lambda a)^* W_k(\lambda a)) \ 
V_j(o)^*
\\ 
&  
= \sum_{ij} \, 
\ovl{\btau_{\lambda(ea)}(\sigma)_{hi}} \ 
\ovl{\btau_{ea}(\lambda)_{ij}} \, 
V_j(o)^*
 = 
%
%(\brho_{\lambda(ea)}(\sigma) \brho_{ao}(\lambda) \psi_K(o))^* 
%\ = \ 
(\btau_{eo}(\sigma\lambda)W_h(o))^* 
\, .
\end{align*}
Plugging the above operators in the expression of 
$\alpha_\lambda^{-1}(X_{\lambda(ea)}(\sigma)) X_{ao}(\lambda)$
we get the cocycle relations (\ref{Aa:2}), thus $X \in Z^1_\Lambda(\mA)$.
The price to pay for the above construction is that the topological content
defined by $\btau$ comes unrelated to the gauge group $G$: even if there is a
$\bU(d)$-connection $B$ giving rise to $\btau$ 
(and hence to $X$), the Lie algebra $\efu(d)$ cannot be interpreted in terms of
$G$-charges. 
To obtain charged cocycles, we may perform a tensor product 
$X'_{ao}(\lambda) \doteq 
X_{ao}(\lambda) \cdot \ad W(o)(\bar{X}_{ao}(\lambda))$, 
with $\bar{X}$ a topologically trivial cocycle
defined as in (\ref{eq.hol.coc.new}); the result is a cocycle 
$X' \in Z^1_\Lambda(\mA)$ having a non-trivial holonomy 
which however is decoupled from the gauge action. 
%
%with explicit expression 
%%
%\begin{equation}
%\label{eq.inv.coc'}
%X'_{ao}(\lambda) \, = \, 
%%X_{ao}(\lambda) \cdot \ad W(o)(\bar{X}_{ao}(\lambda)) \, = \, 
%\sum_{ki} 
%\alpha_\lambda^{-1}(W_k(\lambda a) \psi_i(\lambda a)) \, 
%\psi_i(o)^* (\btau_{ao}(\lambda) W_k(o))^* 
%\, .
%\end{equation}

\paragraph{Cocycles and classical gauge fields.}
We now consider the more familiar situation in which cocycles $X$ 
are constructed in terms of the gauge group $G$.
As observed in previous works \cite{DRV20,Vas19}, these cocycles correspond to
twists of the field net, performed by defining new inclusion maps on $\mF$
in terms of gauge transformations encoding the action of a flat connection
on charged operators. 
As expected, when $G$ is not abelian $X$ in general is 
not observable (essentially, it will transform according the adjoint
representation of $G$), and becomes observable only if we restrict $G$ to those
gauge transformations that coherently extend to the whole twisted field net. 
At the end of the paragraph we briefly discuss how Wilson loops can be used to
reconstruct $X$ from observable quantities.
We start from a continuous, equivariant $G$-cocycle $\btau = (\zeta,\upsilon)$, so that 
(\ref{eq.taucoc}) holds, and define
\begin{equation}
\label{eq.hol.coc.2.new}
X_{ao}(\lambda) \, \doteq \, 
\sum_k^d 
\alpha_\lambda^{-1}(\psi_k(\lambda a)) \, 
(\btau^\brho_{ao}(\lambda) \psi_k(o))^* 
\ \ \, , \ \ \ 
\btau^\brho_{ao}(\lambda) \doteq \brho(\btau_{ao}(\lambda))
\, ,
\end{equation}
where $\brho : G \to \bU(d)$ is the representation under which the 
multiplets $\psi(o)$ transform. 
The computation used in the previous lines shows that $X_{ao}(\lambda)$
fulfills the cocycle equation (\ref{Aa:2}), hence $X \in Z^1_\Lambda(\mF)$.
We note that the term 
$\btau^\brho_{ao}(\lambda) \psi_k(o) = 
\beta_{\upsilon_{a}(\lambda) \zeta_{ao}}(\psi_k(o))$ 
is composed by two factors. 
The former, associated with $\beta_{\upsilon_a(\lambda)}$, 
encodes the $\Lambda$-symmetry expressed in 
terms of a $G$-valued parallel transport, as explained in the previous paragraphs.
The latter factor, defined by $\beta_{\zeta_{ao}}$, is called \emph{a twist} of $\mF$, and encodes the
interaction between the fields generating $\mF$ and the external potential $A$
associated with $(\zeta,\upsilon)$, provided that $G$ is a Lie group (\cite{DRV20,Vas19}). 
In terms of the field net, it yields *-monomorphisms 
\[
\beta_{\zeta_{ao}} : \mF_o \to \mF_a 
\ \, , \ \  
o \subseteq a 
\, , 
\]
replacing the inclusion maps of the initial field net. 
We remark that in this setting we have a \emph{local} notion of 
gauge action, with $G$ acting on each local algebra $\mF_o$ 
in the usual way, and a \emph{global} notion of gauge transformation, 
implemented by families (\emph{sections}) 
$\gamma = \{ \gamma_o \in G \}$ fulfilling the relations
$\zeta_{ao} \gamma_o = \gamma_{a} \zeta_{ao}$,
$o \subseteq a$,
ensuring the compatibility between the twisted inclusion maps and the 
gauge action, 
\begin{equation}
\label{eq.glob.gauge}
\beta_{\zeta_{ao}} \circ\beta_{\gamma_o} \, = \, \beta_{\gamma_{a}}\circ \beta_{\zeta_{ao}} 
\end{equation}
(see \cite[\S 3]{Vas15jncg}).
The fact that $\gamma_a \in G$ is the evaluation on 
$a \in K$ of a section $\gamma$ is equivalent to the property that 
$\gamma_a \zeta_p = \zeta_p \gamma_a$ 
for all loops $p : a \to a$
{\footnote{
This is easily seen by writing 
$p = (a,a_n) * \ldots * (o_i a_i) * \ldots * (o,a)$
and noting that the equalities
$\gamma_a \zeta_p = 
\zeta_{a a_n} \cdots \zeta_{o_i a_i} \gamma_{a_i} \cdots \zeta_{oa} = 
\zeta_p \gamma_a$
hold.
}}:
in other terms, we must have
$\gamma_a \in G_\zeta \doteq G \cap \Hol_a(\zeta)'$.
Note that, in particular, $\kappa \in G_\zeta$. 
Moreover, given an equivariant $G$-cocycle 
$(\zeta,\upsilon)$, by (\ref{eq.AS.n}) we have  
$\upsilon_o(\lambda) \in \Hol_a(\zeta)$.
If we try to verify the gauge invariance of $X$, then we get
\begin{align*}
\beta_g(X_{ao}(\lambda)) & = \, 
\sum_k^d 
\alpha_\lambda^{-1}(\brho(g)\psi_k(\lambda a)) \, 
(\brho(g)\btau^\brho_{ao}(\lambda) \psi_k(o))^* \, , 
\end{align*}
and a sufficient condition to get 
$\beta_g(X_{ao}(\lambda)) = X_{ao}(\lambda)$ is
$ 
[ g , \btau_{ao}(\lambda) ] \equiv 0
$.
The above condition holds for $G$ abelian or $g \in G_\zeta$;
the interpretation is that $X$ is invariant 
only under those gauge transformations that coherently extend to automorphisms
of the twisted net according to (\ref{eq.glob.gauge})
{\footnote{
For $G$ abelian we can take constant sections $\gamma$ fulfilling
(\ref{eq.glob.gauge}), so $G_\zeta = G$.
}}.
Defining $\mA_\zeta(o) \doteq \mF_o \cap G_\zeta'$, we get a net of von Neumann algebras.
Since $\kappa \in G_\zeta$, we have Einstein causality, 
$\mA_\zeta(e) \subseteq \mA_\zeta(o)'$, $e \perp o$.
In conclusion $X \in Z^1_\Lambda(\mA_\zeta)$, however, despite $X$ does not live in $\mA$, 
it defines the localized morphisms $\sigma_o$ that preserve $\mA$. 
Also note that when $\Hol_a(\zeta) \subseteq G \cap G'$ we have $G_\zeta = G$ and 
$X \in Z^1_\Lambda(\mA)$. This occurs in particular when $\Hol_a(\zeta) = \{ \iota \}$, 
that is, when $X$ is topologically trivial.

\medskip

\begin{rem}[Spin] 
\label{rem.spin.stats}
Let $X = (z,y)$ be a covariant cocycle constructed as in (\ref{eq.hol.coc.2.new}).
By (\ref{Ac:6}), we have the representation 
$V_o(\lambda) \doteq z_{p[o,\lambda o]} U^c_\lambda y_o(\lambda)$,
$\lambda \in \Lambda$.
We claim that the eventuality that $V_o(\lambda) \neq I$ for some $\lambda \in \Pi$ 
is related to the manifestation of a non-trivial spin-like structure. 
To see this, we take as an example the free Dirac field in  
Minkowski spacetime, for which $\Lambda = \bSL(2,\bC) \rtimes \bR^4$ and 
$\Pi = \{ \pm \bs1 \in \bSL(2,\bC) \}$.
%
%Note that $U^c(-\bs1)v = -v$ for all $v \in \mH^c$ with half-integer spin.
%
We denote the adjoint action by 
$\alpha_\lambda \doteq \ad_{U^c_\lambda}$,
then note that
$\alpha_{-\bs1}(\psi(o)) = -\psi(o)$ and
$U^c_{-\bs1}$ reduces to the identity on the vacuum sector.
Therefore,
\[
V_o(-\bs1) \, = \, 
z_{p[o,o]} \cdot U^c_{-\bs1} \cdot 
\alpha^{-1}_{-\bs1}(\psi(o)) \, \psi(o)^* \, = \, 
(-\psi(o)) \psi(o)^* \, = \,
-I
\, ,
\]
as claimed. The information of the spin type of $X$ is also carried by 
\[
y_o(-\bs1)  =  
\alpha^{-1}_{-\bs1}(\psi(o)) \, \psi(o)^* = - I \, .
%-\psi(o) \psi(o)^* \, = \, -I \, ,
\]
\end{rem}

\paragraph{Left inverses and Wilson loops.}
Let us consider $X \in Z^1_\Lambda(\mA_\zeta)$, defined as in 
(\ref{eq.hol.coc.2.new}). Then 
$X_{ao}(\lambda) = \bar{X}_{aa}(\lambda) z_{ao}$
where $\bar{X} \in Z^1_\Lambda(\mA)$ is defined by (\ref{eq.hol.coc.new}) and 
\[
z \in Z^1(\mA_\zeta)
\ \, , \ \ 
z_{ao} \, \doteq \, \sum_k \psi_k(a) (\brho(\zeta_{ao})\psi_k(o))^*
\, , 
\]
is defined by twisting $\bar{z}_{ao} \doteq \bar{X}_{ao}(\iota)$ using a 
covariant $G$-cocycle $(\zeta,\upsilon)$. 
In this sense we may say that $X$ is defined by $\bar{X}$ (that is observable)
and $(\zeta,\upsilon)$ (or equivalently by an external $\brho(G)$-potential $A$). 
Now, we can associate to $\bar{X}$ the endomorphisms
$\sigma_o \in {\bf{end}}\mF$ and their left inverses $\phi_o$, 
\[
\sigma_o(F) \doteq \sum_k \psi_k(o) F \psi_k(o)^*
\ \, , \ \ 
\phi_o(F) \doteq \frac{1}{d} \sum_k \psi_k(o)^* F \psi_k(o) 
\ \, , \ \ 
\phi_o\sigma_o(F) = F \, , 
\]
where $F \in \mF_e$, $e \in K$. If 
$p : a \to a$, $p = (ao_n) * \ldots * (o_1a)$,
is a loop, then we may define
$z_p \doteq z_{o_na}^* \cdots z_{o_1a} \in \vee_k \mF_{o_k} \vee \mF_a$, 
and compute 
\begin{align*}
\phi_a(z_p) & = \, 
\frac{1}{d} \sum_{hk} 
\psi_h(a)^* \psi_k(a)
\left( \brho(\zeta_{o_na}^{-1}) \cdots \brho(\zeta_{o_1a}) \psi_k(a) \right)^*
\psi_h(a) 
\\ & = \, {\mathrm{Tr}} 
\left( \brho(\zeta_{o_na}^{-1}) \cdots \brho(\zeta_{o_1a})\right) \cdot I \, , 
\end{align*}
where ${\mathrm{Tr}}$ is the trace on $\bC^d$. 
By the results in Appendix \ref{app.Pbundle},
the matrix in brackets is the path-ordered exponential of $A$ over a loop
$\ell : [0,1] \to \mM$ poset-approximated by $p$. Thus,
\begin{equation}
\label{eq.Wilson.loop}
\phi_a(z_p) \, = \, {\mathrm{Tr}}\mP\exp \oint_\ell A \, . 
\end{equation}
The above equation defines a mapping 
$\mW_A : \pi_1(\mM) \to \bC$, 
$\mW_A(\ell) \doteq \phi_a(z_p)$,
given by the Wilson loops of $A$, and is gauge invariant in the sense
that $\phi_a(z_p) = \phi_a\beta_g(z_p)$ for all $g \in G$. 
As well-known \cite{Gil81,Bar91},
$\mW_A$ allows to reconstruct up to equivalence
the holonomy representation $\pi_1(\mM) \to \brho(G)$ and the connection $A$. 
Therefore the pair $(\bar{X},\mW_A)$ contains all the informations 
needed to reconstruct $X$. 
We remark that this result is of "Tannaka type", in the sense that 
we know from the outset $G , \brho$, and the multiplets $\psi(o)$.
None of these objects is available if we start from 
$\bar{X} \in Z^1_\Lambda(\mA)$ and a map 
$\mW : \pi_1(\mM) \to \bC$ fulfilling the Mandelstam constraints \cite{Gil81},
without even knowing the gauge group $G$.
Therefore we need a further investigation to get a result of "DR-type".

\paragraph{Leptonic field.}
We focus on a free leptonic field 
$\psi(f) \in \mB(\mH)$, 
$f \in \mS(\mD\mM \otimes \bC^2)$, 
carrying the spacetime and gauge symmetries, respectively
\begin{equation}
\label{eq.LFa}
\alpha_\lambda (\psi(f)) \, \doteq \, 
\psi( (S_\lambda \otimes id) f\lambda^{-1} )
\ \ \, , \ \ \ 
\beta_g(\psi(f)) \, \doteq \, g_1 \psi( (id \otimes g_2) f )
\, ,
\end{equation}
where $\lambda \in \Lambda$ and 
$g \equiv ( g_1 , g_2 ) \in G \doteq \bU(1) \times \bSU(2)$.
For the spacetime symmetry, note that we assume that there are well-defined matrices
$S_\lambda$, depending on the choice of the space $\mM$.
The group $\bU(1)$ corresponds to the hypercharge, whilst the electric charge
\[
q \doteq \sigma_3 + \frac{1}{2} Y \in \efg 
\, , \ 
\sigma_3 \doteq {\mathrm{diag}} (1/2,-1/2) 
\, , \  
Y \doteq {\mathrm{diag}} (1,1) 
\, , 
\]
generates the $\bU(1)_{em}$ gauge group 
$( e^{it}  \, , \, e^{it\sigma_3} ) \in G$, 
$t \in \bR$.
%
%(since $tq$ has a non-zero trace for $t \neq 0$, we have that 
%$\exp(tq)$ is in $\bU(2)$ but not in $\bSU(2)$). 
%
We can define $\psi$ by decomposing it into two Dirac fields 
$\psi_1 , \psi_2$ over $\mM$ \cite{DRV20}: given the canonical basis 
$e_1 , e_2 \in \bC^2$ and $f \in \mS(\mD\mM \otimes \bC^2)$, we write 
$f = f_1 \otimes e_1 + f_2 \otimes e_2$, $i=1,2$, 
where $f_i$ are test functions in $\mS(\mD\mM)$, so that
$\psi(f) = \psi_1(f_1) + \psi_2(f_2)$. 
Note that
$q\psi_1(f_1) = \psi_1(f_1)$,
$q\psi_2(f_2) = 0$;
in other terms, $\psi_1$ is charged ("electron"), 
but not $\psi_2$ ("neutrino").
We define $\mF$ as the field net and $\mA$ as the observable net generated
by $G$-invariant field polynomials acting on the Hilbert space of a reference Hadamard state
$\Omega$. To get covariant cocycles, we need:
\begin{itemize}
\item Localized Doplicher-Roberts multiplets carrying representations of $G$,
      whose existence is ensured under standard structural hypothesis for $\mF$;
      %
      %(type ${\mathrm{III}}_1$, split property) that hold in 
      %Minkowski space $\bR^4$ \cite{DP02}; 
      %therefore they also hold in Dirac strings (see the following
      %examples) that are obtained by removing suitable regions by $\bR^4$.
      %
\item A covariant choice $x_o \in o \in K$, $\lambda x_o = x_{\lambda o}$,
      and a continuous covariant $G$-cocycle $(\zeta,\upsilon)$, 
      that is, a principal $G$-bundle endowed with a flat connection $A$.
\end{itemize}
Starting from $A$ we get a covariant cocycle $X \in Z^1_\Lambda(\mA_\zeta)$. 
Since $G_\zeta$ contains at least the hypercharge component $\bU(1)$,
the net $\mA_\zeta$ is always contained in the one generated by polynomials in the
bilocal fields $B(f_1,f_2) \doteq \psi^*(f_1) \psi(f_2)$.

\paragraph{The Dirac string.}
Let $cl\{\bR x\}''$ denote the closure of the causal completion of the $x$-axis
in $\bR^4$.  
We call \emph{the Dirac string} the globally hyperbolic spacetime  
$\mM \doteq \bR^4 \setminus cl\{\bR x\}''$ endowed with the Minkowski metrics. 
The $x$-axis is interpreted as the shielded infinite solenoid of the 
Aharonov-Bohm apparatus, and $\pi_1(\mM) = \bZ$.
By construction $\mM$ is a globally hyperbolic spacetime, therefore we can 
define Hadamard states on standard CAR and CCR algebras associated to 
free quantum fields. 

\medskip 

The symmetry group of $\mM$ is   
$\Lambda_0 \doteq \bR_x \times (\bSO(2)_x \vee \bB_{yz})$,
where $\bR_x$ are the translations along the $x$-axis,
$\bSO(2)_x \simeq \bU(1)$ are the rotations around $x$, and $\bB_{yz}$
is the group generated by the boosts along $y,z$. 
$\Lambda_0$ admits a double covering $q' : \Lambda' \to \Lambda_0$
where $\Lambda'$ --embedded in $\cPo = \bR^4 \rtimes \bSL(2,\bC)$--
is generated by translations along the $x$-axis, matrices 
$r(\vartheta) \in \bSU(2)$, $\vartheta \in \bR$
%
%\[
%r(\vartheta) \, \doteq \, 
%\frac{e^{i\vartheta/2}}{2} (1+\sigma_1) + 
%\frac{e^{-i\vartheta/2}}{2} (1-\sigma_1) 
%\ \, , \ \ 
%\vartheta \in \bR 
%\]
%
(corresponding to rotations around $x$), and matrices 
$b_i(\vartheta)$, $\vartheta \in \bR$, $i=y,z$
(boosts along $y,z$), expressed as usual in terms of the Pauli matrices. 
%
%here, $\sigma_i$, $i=1,2,3$, are the Pauli matrices and $n_2 , n_3 \in \bR^3$ 
%are the unit vectors along $y,z$ respectively. 
%
It turns out that $\Lambda' \simeq \bR_x \times \bSL(2,\bR)$, 
thus $\pi_1(\Lambda') \simeq \bZ$ \cite[\S 5.8]{Hall}
and $\Lambda'$ is a double covering of $\Lambda_0$ with 
$\ker q' = \{ \pm \bs1 \in \bSL(2,\bR) \}$.
By definition of universal covering, there is a surjective group 
morphism $q : \Lambda \to \Lambda'$ with kernel isomorphic to $\bZ$,
and we have $\Pi = \ker(q'q) = q^{-1}(\pm \bs1)$. 
The stabilizer of a double cone $a \subset \mM$ is trivial, in particular
because rotations leaving $a$ invariant are not symmetries of $\mM$ 
(in fact, they map specific points of $\mM$ into points of the $x$-axis).
Therefore any flat $G$-connection $A$ defines
an equivariant $G$-cocycle $(\zeta,\upsilon)$, 
where $K$ is the poset of double cones.

Let us now consider the net $\mF$ defined by the free leptonic field realized in 
a reference Hadamard state $\omega$. 
We assume that $\omega$ is $\Lambda'$-invariant, 
so that there exists a unitary representation 
$U^c : \Lambda' \to \mU(\mH^c)$
implementing the symmetry 
$\alpha_\lambda \doteq \ad_{U^c_{q(\lambda)}}$, 
$\lambda \in \Lambda$.
This happens, for example, when $\omega$ is the restriction to $\mF$ of the Fock state on $\bR^4$.

With this input, given a $G$-equivariant cocycle $(\zeta,\upsilon)$ we construct the covariant cocycle 
$X \in Z^1_\Lambda(\mA_\zeta)$ as in (\ref{eq.hol.coc.2.new}), with 
$\psi_k(\lambda a) = \alpha_\lambda(\psi_k(a))$ transforming in accord with the defining representation
$G \to \bU(2)$, $(g_1,g_2) \mapsto g_1 g_2$.
Note that $\Hol_a(\zeta)$ is abelian, being generated by a single $g_\zeta \in G$ corresponding to 
the holonomy of $A$ along the generator of $\pi_1(\mM)$; 
therefore $G_\zeta$ contains at least $\Hol_a(\zeta)$ itself besides the 
hypercharge component $\bU(1)$.
Alternatively, we may take $G$-invariant rank $d$ multiplets $W(o)$, $o \in K$,
and consider $\bU(d)$-equivariant cocycles $\btau$ to construct cocycles as in 
(\ref{eq.inv.coc}).
To analyze the spin of a cocycle $X$ defined in the above terms, we compute the character of Lemma \ref{Ac:8}
\begin{align*}
y_o(\bs\kappa) \, = \, 
\sum_k \alpha_{q(\bs\kappa)}^{-1}(\psi_k(o)) \psi_k(o)^* \, = \, \pm I
 \, , \qquad
\bs\kappa \in q^{-1}(\pm\bs1) \in \Pi 
\, .
\end{align*}
Constructing the representation 
$V_o : \Lambda \to \mU(\mH^c)$ of Remark \ref{rem.spin.stats}
we find $V_o(\bs\kappa) = -I$ for all $\bs\kappa \in q^{-1}(-\bs1)$,
concluding that $V_o(\bs\kappa)$ equals the statistical phase $\eps(X)$ 
that is evidently $-I$ because of the fermionic nature of $\psi(o)$.
In other terms, we have evidence that the spin-statistics theorem
holds, even if the rotation group $\bSO(3)$ is not a symmetry of $\mM$.
It would be therefore of interest to find a theoretic explanation of 
this fact.

\paragraph{$G$-connections and the double Dirac string.}
We take the $x$-axis $(0,\bR,0,0)$ and its translated 
$(0,\bR,1,0)$, that we denote by $x'$. 
Then we define the \emph{double Dirac string} 
$\mM \doteq \bR^4 \setminus cl\{ \bR x \cup \bR x' \}''$.
The interpretation is that $x,x'$ correspond to two shielded 
ideally infinite solenoids, and $\pi_1(\mM)$ is isomorphic to 
the free group $\bF_2$. 
We have the simply connected symmetry group 
$\Lambda_0 = \Lambda = \bR_x \times \bB_z$
(translations along $x$, boost in the direction $z$).
Analogously to the Dirac string, double cones in $\mM$ have a trivial
stabilizer. 
Since $\pi_1(\mM) \simeq \bF_2$, 
to construct a covariant cocycle with non-abelian holonomy
it suffices to take a pair $g_1 , g_2 \in G$ with $[g_1 , g_2] \neq 0$;
the Barrett theorem \cite{Bar91} then ensures that there is a 
flat $G$-connection $A$ such that 
\[
g_k \, = \, \sP\exp \oint_{\ell_k} A 
 \, , \qquad 
k=1,2
\, ,
\]
where $\ell_1 , \ell_2$ are generators of $\pi_1(\mM)$. 
In this way we get a covariant cocycle $X \in Z^1_\Lambda(\mA_\zeta)$ 
with holonomy determined by $g_1 , g_2$.
The representation $V_o$ of Remark \ref{rem.spin.stats} is defined on $\Lambda$, 
that is simply connected and lacks of rotation subgroups, 
therefore the notion of spin trivializes. 
However, the statistical phase $\vareps(X) = -I$ is well-defined.

%%%%%%%%%%%%%%%%%%%%%%%%%%%%%%%%%%%%%%%%%%%%%%%%%%%%%%%%%%%%%

\section{Outlook}
\label{C}

In the present work we discussed superselection sectors in 
4d curved spacetimes, analyzing covariance in the presence of 
non-trivial topologies and non-abelian gauge groups.
The language that we adopted is again that of covariant cohomology, 
yet we gave an equivalent description in terms of covariant
net representations.  
A missing part of our analysis is the proof that the covariant 
superselection sectors discussed here exhibit  
charge composition and permutation symmetry. 
This has been proved in spacetimes with trivial topology \cite{CRV24}, 
and the proof for the general case will be given in a future publication. 

\medskip 

In our models, we discussed sectors with a non-trivial topological component
in the presence of non-abelian gauge groups $G$. We found that the
corresponding covariant cocycles $X$ are in general invariant only under 
the action of the centre of $G$ ("hypercharge"), and that the left inverse, 
evaluated on holonomies of $X$, yields the Wilson loops of the
connection defined by $X$.
This poses the question, that is object of a work in progress,
of encoding Wilson loops at the level of the observable net, 
in such a way to having the same information carried by the initial 
non-observable cocycles. 

\medskip 

A last point that in our opinion deserves further investigations is 
whether there exists in our general framework a relation between the "spin",
intended as the character of Lemma \ref{Ac:8}, and the statistical phase.
We exhibited both positive and negative examples in this sense. 
However, we would like to give a general result generalizing the actual
versions of the spin-statistics theorem in curved spacetime,   
that assume the existence of a rotation subgroup \cite{GLRV01} that 
--as we saw-- in general is lacking.

%%%%%%%%%%%%%%%%%%%%%%%%%%%%%%%%%%%%%%%%%%%%%%%%%%%%%%%%%%%%%
\appendix

\section{Poset approximation}
\label{XA}

We recall just a basic result about homotopy equivalence of paths in a poset $K$ (reference for this section is \cite{Ruz05}). 
\begin{enumerate}
\item[h1] Given a path $p:o_1\to o_2$:  then $\iota_{o_2}*p\simeq p\simeq p*\iota_{o_1}$
and $\overline{p}*p\simeq\iota_{o_1}$, where $\overline{p}$ is the opposite of $p$ and 
$\iota_o\doteq(o,o)$ is the trivial path at $o$.
\item[h2] Any two paths with the same starting and endpoints which are supported within 
one element of $K$ are homotopy equivalent. 
\end{enumerate} 
Now, given a path $p=(a_m,a_{m-1})*\cdots *(a_2,a_1)$ we say that a path $q$ is \textbf{nested} 
within $p$ if it admits a decomposition  $q=q_{m-1}*q_{m-2}\cdots *q_1$ 
where each subpath  $q_i:o_{i}\to o_{i+1}$ is supported within either $a_i$ or $a_{i+1}$ 
and $o_i\leq a_i$ for $i=1,\ldots, m-1$.
\begin{lem}
\label{XA:1}
If $q:o_1\to o_{m}$ is nested within $p:a_1\to a_m$ then 
$p\simeq (a_m,o_m)*q*(o_1,a_1)$.
\end{lem}
\begin{proof}
Within this proof we denote the starting point and the endpoint of a path $p$ by $s(p)$ and $t(p)$
respectively. By property h2 of nested paths we have 
\[
(a_{i+1},a_{i})\simeq (a_{i+1}, t(q_i))*q_i* (s(q_i),a_{i})
\]
By $h1$ and $h2$, composing these homotopies for $i=1,\ldots, m-1$ yields 
\[
p= *^{m-1}_{i=1}(a_{i+1},a_{i})\simeq *^{m-1}_{i=1}(a_{i+1}, t(q_i))*q_i* (s(q_i),a_{i})
\simeq  
(a_m, o_n)*q*(o_1,a_{1}) 
\]
because $s(q_{i+1})=t(q_{i})$ and $(s(q_{i+1}),a_{i+1})*(a_{i+1}, t(q_i))$ is equivalent to the trivial path.
\end{proof}

Let $\Lambda$ be a topological group acting continuously on $K$, let $\gamma:[0,1]\to\Lambda$ be a continuous curve, and fix $o\in K$. For each $t\in[0,1]$, choose $a_t\in K$ such that $a_t>\gamma(t)o$. By continuity of the action, there exists a neighborhood $\mathcal U_t$ of $\gamma(t)$ such that $a_t>\tau o$ for every $\tau\in\mathcal U_t$. By continuity of $\gamma$, we can then find an open interval $I_t\subseteq[0,1]$ containing $t$ such that
\[
\gamma(s)o<a_t,\qquad s\in I_t\, .
\]
By compactness, we can extract a finite subcover $\{I_k\}_{k=1}^N$ of $[0,1]$. Consequently, there exists a subdivision $0=s_0<s_1<\cdots<s_n=1$
such that each subinterval $[s_{i-1},s_i]$ is contained in one of the intervals $I_k$. In particular 
for each $i$ there is $a_i$ such that
\[
\gamma(s)o<a_i,\qquad s\in[s_{i-1},s_i] \, .
\]
We can therefore define 
\begin{equation}
\label{XA:2a}
b_i\doteq(\gamma(s_i)o,a_i)*(a_i,\gamma(s_{i-1})o)\, , \qquad i=1,\ldots, n 
\end{equation}
and  call $a_i$ the \emph{support} of $b_i$. Finally we call a \textbf{poset approximation} of $\gamma_o:t\mapsto\gamma(t)o$ the path
\begin{equation}\label{XA:2}
p_{[\gamma_o]} \doteq b_n*b_{n-1}*\cdots*b_1 : \gamma(0)o\to\gamma(1)o
\end{equation}
Two observations are in order about this definition. 

(1) We can refine the subdivision
of $[0,1]$ without changing the homotopy class of the path $p_{[\gamma_o]}$. In fact, if 
Let $[s_{i-1},s_{i}]$ be an interval 
of the above subdivision to this interval is associated the support $a_i$. Divide this interval as $[s_{i-1}, v]\cup [v,s_{i}]=[s_{i-1},s_{i}]$. Then the path 
\[
(\gamma(s_i)o,a_i)*(a_i,\gamma(v)o)*(\gamma(v)o,a_i)*(a_i,\gamma(s_{i-1})o)
\]  
is nested within $b_i$ and have the same starting and ending point as $b_i$. So by Lemma \ref{XA:1} they are homotopy equivalent.

(2) It is not a lost of generality to consider only  curves 
defined in $[0,1]$ since a rescaling of the parameter of the curves that keeps the orientation, gives the same poset approximation. 

\begin{lem}
\label{XA:3}
All the poset approximations of the curve $\gamma(t)o$ are homotopy equivalent. 
\end{lem}
\begin{proof}
Given $p_{[\gamma_o]}$ and another poset approximation, $\tilde p$ to say,  we can assume by the previous observation that they are defined  on the same partition of $[0,1]$. So to each interval  
$[s_{i-1},s_{i}]$, for $i=1,\ldots, n$, of this partition are associated 
the path 
$b_i= (\gamma(s_i)o,a_i)*(a_i,\gamma(s_{i-1})o)$ of $p_{[\gamma_o]}$ 
and the path 
$\tilde b_i=(\gamma(s_i)o,\tilde a_i)*(\tilde a_i,\gamma(s_{i-1})o)$
of $\tilde p$. 
Take an inclusion $e < o$ and observe that for $s\in[s_{i-1},s_i]$ we have 
$\gamma(s)e < \gamma(s)o < a_i,\tilde a_i$.
Proceed as above to get a subdivision $t_k$, for $k=0,\ldots,m$, of the interval $[s_{i-1},s_i]$
and we know that for any $k$ and any $t\in [t_k,t_{k+1}]$  there is $\tau_k$ s.t. 
$\gamma(t)e<\gamma(\tau_k)o< a_i,\tilde a_i$.
So,  define 
\[
d_{k+1} \doteq (\gamma(t_{k+1})e,\gamma(\tau_k)o)*(\gamma(\tau_k)o,\gamma(t_{k})e)\, ,  \qquad  k=0,1,2,\ldots, m-1\,  , 
\]
and  $q_i\doteq d_m* d_{m-1}*\cdots * d_1$, for $i=1,\dots, n$.  
By construction $q_i$ is nested both within $b_i$ and $\tilde b_i$; hence 
the path $q\doteq q_n*q_{n-1}*\cdots* q_1: \gamma(0)e\to\gamma(1)e$
is nested within  $p_{[\gamma_o]}$
and $\tilde p$. So by Lemma \ref{XA:1}  
$p_{[\gamma_o]}\simeq 
(\gamma(1) o,\gamma(1) e)*q*(\gamma(0)e,\gamma(0)o)\simeq \tilde p$. 
\end{proof} 
\begin{lem}
\label{XA:4}
Let $\gamma,\beta:[0,1]\to\Lambda$ two homotopy equivalent paths. 
Then, for any $o$ the poset approximations of $\gamma(t)o$ and $\beta(t)o$ are homotopy equivalent in $K$. 
\end{lem} 
\begin{proof}
Let $h(t,s):[0,1]\times[0,1]$ be the homotopy s.t. $h(t,0)=\gamma(t)$ and $h(t,1)=\beta(t)$. Given $o$, using  the same idea as before, the  continuity of the action 
gives a grid partition $[t_k,t_{k+1}]\times [s_i,s_{i+1}]$ of $[0,1]\times [0,1]$ with supports
\[
h(t,s)o< a_{ki},   \qquad  (t,s)\in [t_k,t_{k+1}]\times [s_i,s_{i+1}]
\]
for $k=0,\ldots, m-1$ and $i=0,\dots n-1$. 
Proceeding as before we get a poset approximation $p_{[h(\cdot,0)_o]}$ of $\gamma$ and 
$p_{[h(\cdot,1)_o]}$ of $\beta$. To prove homotopy equivalence we observe that for each cell $(k,i)$
the boundary paths are supported within $a_{k,i}$, giving local plaquette relation    
\[
b_{(k+1,i)(k,i)}\simeq b_{(k+1,i)(k+1,i+1)}*b_{(k+1,i+1)(k,i+1)}* b_{(k,i+1)(k,i)} \, ,    
\]
where $b_{(k+1,i)(k,i)}$ is defined according to \eqref{XA:2a} as   
\[
b_{(k+1,i)(k,i)}\doteq  (h(t_{k+1},s_i)o, a_{ki}) *(a_{ki}, h(t_k,s_i)o) \ . 
\]
and the other elements of the plaquette analogously.
Along common edges of adjacent cells, the intermediate boundary paths have opposite orientations but different supports. Nevertheless, they cancel up to homotopy by a nested-path argument, as in Lemma  \ref{XA:3}. Composing all grid plaquettes thus yields $p_{[h(\cdot,0)_o]} \simeq p_{[h(\cdot,1)_o]}$. 
\end{proof}
It is easily seen from these two results that when we pass to the opposite 
of a poset approximation of a curve $\gamma(t)o$ we have
\begin{equation}
\label{XA:4a}
\overline{p_{\gamma_o}}\simeq p_{\overline{\gamma}_o}
\end{equation}
where $\overline{\gamma}(t)o= \gamma(1-t)o$ for $t\in[0,1]$. Furthermore, for any $o\leq a$ 
\begin{equation}
\label{XA:4b}
 p_{[\gamma_a]}\simeq (\gamma(1)a,\gamma(1)o)*p_{[\gamma_o]}*(\gamma(0)o,\gamma(0)a)
\end{equation}
because we can choose the poset approximations $p_{[\gamma_o]}$ nested within $p_{[\gamma_a]}$. 

Assume that $\Lambda$ is arcwise connected and simply connected. By the previous lemma, the poset approximation is independent of the chosen curve joining any two elements $\lambda,\sigma\in\Lambda$. Hence, we use the notation:
\[
p_{[\beta o,\lambda o]}\doteq p_{[\gamma_o]} \, , \qquad \gamma:\lambda\to\beta, \ o\in K\, .
\]
\begin{lem}
\label{XA:5}
If $\Lambda$ is simply connected, then, for any 
$\tau,\lambda,\sigma\in\Lambda$ and $o\in K$, we have: 
\begin{itemize}
\item[(i)] $p_{[\lambda o,\sigma o]}*p_{[\sigma o ,\tau o]}= 
p_{[\lambda o,\tau o]}$;
\item[(ii)] $\tau(p_{[\lambda o,\sigma o]})\simeq p_{[\tau\lambda o,\tau\sigma o]}$.  
\end{itemize}
\end{lem}
\begin{proof}
$(i)$ Rescaling the concatenated path $(\gamma*\tilde{\gamma})(t)o$ yields a subdivision whose poset approximation is $p_{[\lambda o, \sigma o]}*p_{[\sigma o, \tau o]}$, which is homotopic to $p_{[\lambda o, \tau o]}$ by Lemma \ref{XA:3}.
$(ii)$ Since the $\Lambda$-action preserves poset inclusions ($o \le a \implies \tau o \le \tau a$), applying $\tau$ directly maps the poset approximation of $\gamma(t)o$ to that of $(\tau \cdot \gamma(t))o$, which is homotopic to $p_{[\tau\lambda o, \tau\sigma o]}$ by Lemma \ref{XA:4}. 
\end{proof}

\section{Covariant cocycles over posets and flat connections}
\label{app.Pbundle}
In this section we give an interpretation of equivariant cocycles in terms of 
differential geometry, obtaining in this way a method for their construction.
To this end we make use of some notions on connections, that we take from 
\cite[II.2]{BM}, \cite[\S II]{KN}, \cite{Bar91}.
Some objects that we will introduce are closely related to the analogues
in the settings of posets, thus we use the same notation in bold symbol.

\medskip 

We start from a morphism $\bsu : \pi_1(\mM) \to G$, defining
the flat principal $G$-bundle $\bsp : \mP_\bsu \to \mM$ and the 
induced vector bundle $\mP_{u,\efg} \doteq \mP_\bsu \times_\ad \efg$,
where $\efg$ is the Lie algebra and $\ad : G \to \bGL(\efg)$
the adjoint action.
By construction, there are local trivializations 
$\bsp_o : \mP_\bsu \restriction_o \, \to o \times G$, $o \in K$,
inducing transition maps 
$\bs{\zeta}_{ao}(x) \in G$, $x \in a \cap o$;
%
%where by definition $\bs{\zeta}_{ao}(x) \in G$ is such that
%%
%$s_a(x) \bs{\zeta}_{ao}(x) = s_o(x)$.
%
since $\mP_\bsu$ is locally constant, $\bs{\zeta}_{ao}$ are locally constant. 
By construction, $\mP_\bsu$ is endowed with a flat connection 
$A(v) \in \mS(\mP_{\bsu,\efg})$, $v \in \mS(\mT\mP_\bsu)$,
where $\mT \cdot$ is the tangent bundle and $\mS(\cdot)$ 
the space of sections.
$A$ is locally represented by vector potentials 
$A_o(x) = A_o^{\mu,i}(x) \, T_i \otimes dx_\mu$,
where $A_o^{\mu,i} \in C^\infty(o)$ and $T_i$ are the generators of $G$.
On the overlaps $a \cap o$, the local vector potentials are related
by the gauge transformations 
\begin{equation}
\label{eq.fb.03}
A_a \, = \, 
\ad_{\bs{\zeta}_{ao}}(A_o) + \bs{\zeta}_{ao}^{-1}d\bs{\zeta}_{ao} \, = \, 
\ad_{\bs{\zeta}_{ao}} (A_o)
\, .
\end{equation}
If $\gamma : [0,1] \to \mM$ is a curve and 
$P_\gamma : \mP_{\gamma(0)} \to \mP_{\gamma(1)}$ 
its parallel transport, then we can express $\bs{\zeta}_{ao}$ in the following way.
We make a choice $x_o \in o$, $o \in K$, and consider simple curves 
$\gamma(x_a,x_o) : x_o \to x_a$, $\supp(\gamma(x_a,x_o)) \subset a \cup o$, 
that necessarily meet $a \cap o$.
Applying \cite[Lemma 2.1]{Vas19}, \cite[\S 14.3]{Ste}, we get 
\begin{equation}
\label{eq.fb.12}
%\bs{\zeta}_{ao} \, = \, \sP\exp\int_{\gamma(x_a,x_o)} A_{o'}
%\ \ \, , \ \ \ 
\bsp_a P_{\gamma(x_a,x_o)} \bsp_o^{-1}(x_o,h)
\, = \, 
(x_a , \bs{\zeta}_{ao}h)
 \, , \qquad
a \cap o \neq \emptyset 
\, ;
\end{equation}
when $a \supseteq  o$, the above expression takes the form
\begin{equation}
\label{eq.fb.12'}
\bs{\zeta}_{ao} \, = \, \sP\exp\int_{\gamma(x_{o'},x_o)} A_{o'}
\ \, , \ \ 
\bsp_a P_{\gamma(x_a,x_o)} \bsp_o^{-1}(x_o,h)
\, = \, 
(x_a , \bs{\zeta}_{ao}h)
\, ,
\end{equation}
and it is worth to remark that by construction 
\begin{equation}
\label{eq.fb.11}
\gamma( x_{e} , x_o ) \, \sim \, 
\gamma( x_{e} , x_a ) * \gamma( x_a , x_o ) 
 \, , \qquad
o \subseteq a \subseteq e
\, .
\end{equation}
In case of a generic curve 
$\gamma : [0,1] \to \mM$, $\gamma(0) \in o$, $\gamma(1) \in a$,
with $a,o$ possibly disjoint, we cover $\supp(\gamma)$ with a path 
$p = 
(a,a_n) * \ldots * (o_i,a_i) * \ldots * (o,a_1)$,
where $o_i \subset a_i \cap a_{i+1}$, and split 
$\gamma = \gamma_n * \ldots * \gamma_1$, 
$\supp(\gamma_i) \subset a_i$, 
finding
\begin{align*}
\bsp_n P_\gamma \bsp_1^{-1}(x,h) 
& = \ 
\bsp_a P_{\gamma_n} \bsp_{n-1}^{-1} \ldots 
\bsp_2 P_{\gamma_2} \bsp_1^{-1} 
\bsp_1 P_{\gamma,1} \bsp_o^{-1}(x,h)
\\ & = \, 
(x,\bs{\zeta}_{n,n-1} \ldots \, \bs{\zeta}_{2,1} h)
\, .
\end{align*}
Here, to be concise, we wrote 
$\bsp_i : \mP_\bsu \restriction_{a_i} \, \to a_i \times G$
for the local charts over $a_i \in K$ and $\bs{\zeta}_{i,i-1}$ 
for the transition maps on the overlaps $a_i \cap a_{i-1}$. 
In conclusion, we get 
\begin{equation}
\label{eq.fb.05}
\left\{
\begin{array}{l}
\bsp_n P_\gamma \, \bsp_1^{-1}(\gamma(0),h) \, = \, 
( \gamma(1) \, , \, \bs\upsilon_\gamma h ) \, ,
\\ \\
\bs\upsilon_\gamma \, \doteq \, 
\bs{\zeta}_{n,n-1} \bs{\zeta}_{n-1,n-2} \cdots \bs{\zeta}_{2,1} 
\, .
\end{array}
\right.
\end{equation}
We now make the $\Lambda$-action come into play. 
As a first step we note that, since $\Lambda$ is simply connected, 
for any $\lambda \in \Lambda$ there is a unique up-to-homotopy 
curve $\hat{\lambda}$ such that $\hat{\lambda}(0) = 1$ and
$\hat{\lambda}(1) = \lambda$. 
Therefore, for any $x \in \mM$ we have the curves 
$\gamma(\hat{\lambda},x)(t) \doteq \hat{\lambda}(t)x$ 
joining $x$ and $\lambda x$. 
We can now lift $\lambda \in \Lambda$ to automorphisms 
$\lambda^\uparrow \in \Aut\mP_\bsu$ by setting
\begin{equation}
\label{eq.fb.02}
\lambda^\uparrow y \, \doteq \, 
P_{\gamma(\hat{\lambda} \, , \, \bsp(y))} y
\ \ \, , \ \ \ 
y \in \mP_\bsu 
\, .
\end{equation}
Since $\Lambda$ is simply connected, we have a homotopy 
$\wa{\sigma\lambda} \sim 
\hat{\sigma} \lambda * \hat{\lambda}$,
where $(\hat{\sigma} \lambda)(t) = \hat{\sigma}(t)\lambda$, 
$t \in [0,1]$, joins $\lambda$ and $\sigma\lambda$;
setting $x \doteq \bsp(y)$, the curve in $\mM$ associated to 
$\hat{\sigma} \lambda$ is $\gamma( \hat{\sigma} , \lambda x )$,
joining $\lambda x$ and $\sigma\lambda x$. 
Since $\hat{\sigma} \lambda * \hat{\lambda} \sim \wa{\sigma\lambda}$,
we have
\begin{equation}
\label{eq.fb.16}
\gamma(\wa{\sigma\lambda},x) \, \sim \, 
\gamma(\hat{\sigma},\lambda x) * \gamma(\hat{\lambda},x) 
\, , 
\end{equation}
therefore by homotopy invariance of the parallel transport we get 
\[
(\sigma\lambda)^\uparrow y  \, = \, 
P_{\gamma(\wa{\sigma\lambda},x)}y \, = \, 
P_{\gamma(\hat{\sigma},\lambda x) * \gamma(\hat{\lambda},x)} y \, = \, 
P_{\gamma(\hat{\sigma},\lambda x)} \, P_{\gamma(\hat{\lambda},x)} y \, = \, 
P_{\gamma(\hat{\sigma},\lambda x)} \, \lambda^\uparrow y \, = \, 
\sigma^\uparrow \lambda^\uparrow y 
\, ,
\]
and the mapping $\lambda \mapsto \lambda^\uparrow$ is a morphism.
Let now us consider the curves $\gamma(\hat{\lambda},x_o)$, $o \in K$.
We assume that the assignment $x_o \in o$, $o \in K$, fulfills
the covariance condition
\begin{equation}
\label{eq.fb.13}
\lambda x_o = x_{\lambda o}
\ \ \, , \ \ \ 
o \in K , \lambda \in \Lambda
\, .
\end{equation}
\begin{lem}
Assume that (\ref{eq.fb.13}) holds then the following properties hold:
\begin{equation}
\label{eq.fb.08} 
\bs\upsilon_o(\sigma\lambda) \, = \, 
\bs\upsilon_{\lambda o}(\sigma) \, \bs\upsilon_\lambda(o) 
 \  \  , \ \ 
\bs\upsilon_o(\lambda) \doteq \bs\upsilon_{\gamma( \hat{\lambda} \, , x_o )}
 \, , \qquad 
\sigma,\lambda \in \Lambda \, , \, o \in K \, ;
\end{equation}
\begin{equation}
\label{eq.fb.08.a}
\gamma(\hat{\lambda} , x_a ) 
\, \sim \, 
\gamma(x_{\lambda a} , x_{\lambda o}) * \gamma(\hat{\lambda} , x_o) *
\gamma(x_o , x_a)
\  , \qquad  
o \subseteq a \, , \, \lambda \in \Lambda \, ; 
\end{equation}
\begin{equation}
\label{eq.fb.14} 
\bs{\zeta}_{\lambda (ao)} \, \bs\upsilon_o(\lambda) \, = \, 
\bs\upsilon_a(\lambda) \bs{\zeta}_{ao} 
\  , \qquad  
o \subseteq a \, , \, \lambda \in \Lambda
\, .
\end{equation}
\end{lem}

\begin{proof}
(\ref{eq.fb.08} ) and (\ref{eq.fb.08.a}) follow by Lemma \ref{XA:5}.
To prove (\ref{eq.fb.14}), we note that by (\ref{eq.fb.08.a}) it turns out
$P_{\gamma( \hat{\lambda} , x_a )} P_{ x_a , x_o } =
P_{ \lambda x_a , \lambda x_o } P_{ \gamma( \hat{\lambda} , x_o ) }$.
We write explicitly the involved factors 
\[
\left\{
\begin{array}{lcl}
\bsp_{\lambda a} P_{\gamma( \hat{\lambda} , x_a )} \bsp_a^{-1}
(x_a,1)
\, = \, 
( x_{\lambda a} , \bs\upsilon_a(\lambda))
& , &
\bsp_a P_{\gamma( x_a , x_o )} \bsp_o^{-1} (x_o,1)
\, = \, 
( x_a , \bs{\zeta}_{ao}) \, ,
\\
\bsp_{\lambda a} P_{\gamma( \lambda x_a , \lambda x_o )} 
\bsp_{\lambda o}^{-1} (x_{\lambda o} , 1)
\, = \, 
( x_{\lambda a} , \bs{\zeta}_{\lambda a \lambda o})
& , &
\bsp_{\lambda o} P_{\gamma( \hat{\lambda} , x_o )} \bsp_o^{-1}
(x_o , 1)
\, = \, 
( x_{\lambda o} , \bs\upsilon_o(\lambda))
\, .
\end{array}
\right.
\]
Composing the above terms, we get (\ref{eq.fb.14}) as desired. 
\end{proof}

\begin{prop}
\label{prop.cont.conn}
Let $\mM$ be $\Lambda$-manifold.
Let $x_o \in o \in K$ be an assignment fulfilling covariance (\ref{eq.fb.13}).
Then any principal $G$-bundle $\mP_\bsu$ with a flat connection $A$
defines a continuous $\Lambda$-equivariant $G$-cocycle 
$(\zeta,\upsilon)$.
On the converse, provided that $K$ is a base of arcwise and simply connected open
subsets of $\mM$, any $(\zeta,\upsilon)$ defines a flat connection $A$
on a principal $G$-bundle $\mP_\bsu$.
\end{prop}

\begin{proof}
With the definitions of the previous lines, 
$(\bs\zeta,\bs\upsilon)$ is a covariant $G$-cocycle, thus it remains to check the continuity condition. 
To this end, as a first step we note that by continuity of the action of $\Lambda$ on $\mM$ 
for any pair $o \subset a \in K$ such that $cl(o) \subset a$ it turns out that there exists 
the desired neighborhood $V_{ao} \ni 1$ such that $\lambda o \subset a$
for all $\lambda \in V_{ao}$.
The remaining continuity conditions follow by  
elementary continuity properties of the path integrals
\[
\bs\zeta_{a \, \lambda o} \, = \, 
\sP\exp \int_{\gamma( x_a , \lambda x_o )} A_a 
\ \ \ \, , \ \ \ \ 
\bs\upsilon_o(\lambda) \, = \, 
\sP\exp\int_{\gamma(\hat{\lambda},x_o) } A_a
\, ,
\]
where in both cases we took $\lambda \in V_{ao}$, 
a neighborhood in which necessarily one falls in the limit 
$\lambda \to \iota$ (so that $\gamma(x_a,\lambda x_o)$,
$\gamma(\hat{\lambda},x_o)$ have supports in $a$). 
This proves that $A$ defines $(\zeta,\upsilon)$.
On the converse, given a cocycle $(\zeta,\upsilon)$ we know from 
\cite{Ruz05,RRV09,Vas15} that $\zeta$ defines a morphism 
$\bsu : \pi_1(\mM) \to G$, from which we can reconstruct both 
$\mP_\bsu$ and $A$ as explained in the beginning of this section.
This concludes the proof. 
\end{proof}

\noindent\textbf{Acknowledgements}. The authors gratefully acknowledge GNAMPA-INdAM. GR acknowledges the Excellence Project 2023-2027 MatMod@TOV (CUP E83C23000330006). EV and FC gratefully acknowledge the kind hospitality of the Department of Mathematics, University of Rome “Tor Vergata” in the final
stage of the present work. The authors proudly embrace the Slow-Maths movement!

\begin{comment}

\newpage 
\section{Computations with the Lorentz group}

We start by recalling the definition of the Lorentz action on $\bR^4$. 
To this end, we make use of the map
%
\[
\varsigma(x) \doteq 
\frac{\sqrt{\underline{x}}}{\tau(a)}
\ \, , \ \ 
\underline{x} \, \doteq \, 
\left(
\begin{array}{ccc}
x^0 + x^3 &,& x^1 - ix^2  \\
x^1 + ix^2 &,& x^0 - x^3
\end{array}
\right) 
\, , 
\]
%
defined for all $x$ in the time shell 
%
$\sH_a \doteq \{ x_0^2 - |\bsx|^2 = \tau(a)^2 \}$. 
%
Note that $\underline{x} = \underline{x}^*$ has eigenvalues $x_0 \pm |\bsx|$,
therefore it is a positive matrix for all $x \in \sH_a$ and its square root
is well-defined. Moreover, 
%
\[
\varsigma(x) = \varsigma(x)^* \ \, , \ \ 
\tau(a)^2 \varsigma(x)^2 = \underline{x} 
\, . 
\] 
%
With the above notions, the Lorentz action is defined by  
%
\[
\underline{\vartheta x} \, \doteq \, 
\vartheta \underline{x} \vartheta^* \, . 
\]
%
Now, we note that 
%
\[
\underline{x_a} \, = \, 
\left(
\begin{array}{ccc}
\tau(a) &,& 0 \\
0 &,& \tau(a)
\end{array}
\right) \, = \, \tau(a)^2 1 
\ \, , \ \ 
\varsigma(x_a) = 1
\, . 
\]
%
Therefore, 
%
\[
\underline{\varsigma(\vartheta x_a) x_a} \, = \, 
\varsigma(\vartheta x_a) \underline{x_a} \varsigma(\vartheta x_a)^* \, = \, 
\tau(a)^2 \varsigma(\vartheta x_a)^2 \, = \, \underline{\vartheta x_a}
\, . 
\]
%
In other terms, we proved that 
%
\[
\varsigma(\vartheta x_a) x_a \, = \, \vartheta x_a \, .
\]

\end{comment}

\end{document}